\documentclass[10pt,aps,prd,floatfix,showpacs,twocolumn,superscriptaddress]{revtex4-2}

\usepackage[normalem]{ulem}
\usepackage{graphicx}
\usepackage{amsmath, amsfonts, amssymb, bm}
\usepackage{soul}
\usepackage{tabularx}
\usepackage{slashed}

\usepackage{amstext}
\usepackage{mathrsfs}
\usepackage{hyperref}
\usepackage{color}
\hypersetup{
    colorlinks=true,
    allcolors=blue
}

\begin{document}

\title{Generation and transport of electron-positron beams using flying-focus pulses with orbital angular momentum}
\author{Md Reshad Ur Rahman}
\email{mrahm18@ur.rochester.edu}
\affiliation{Department of Physics and Astronomy, University of Rochester, Rochester, New York 14627, USA}
\affiliation{Laboratory for Laser Energetics, University of Rochester, Rochester, New York 14623, USA}
\author{Martin S. Formanek}
\affiliation{ELI Beamlines Facility, The Extreme Light Infrastructure ERIC, 252 41 Doln\'{i} B\v{r}e\v{z}any, Czech Republic}
\author{Elias Gerstmayr}
\affiliation{School of Mathematics and Physics, Queen's University Belfast, BT7 1NN, Belfast, UK}
\author{Dillon Ramsey}
\affiliation{Laboratory for Laser Energetics, University of Rochester, Rochester, New York 14623, USA}
\author{John P. Palastro}
\affiliation{Laboratory for Laser Energetics, University of Rochester, Rochester, New York 14623, USA}
\author{Antonino Di Piazza}
\affiliation{Department of Physics and Astronomy, University of Rochester, Rochester, New York 14627, USA}
\affiliation{Laboratory for Laser Energetics, University of Rochester, Rochester, New York 14623, USA}

\begin{abstract}
The decay of a photon into an electron-positron pair in an intense laser pulse is one of the most fundamental processes in strong-field quantum electrodynamics. We demonstrate the capability of a flying-focus (FF) laser pulse with $\ell = 1$ orbital angular momentum (OAM), when colliding with a high-energy photon beam, to both produce electron-positron pairs and transversely confine them over millimeter-scale distances. In contrast to a conventional stationary-focus Laguerre-Gaussian (SFLG) laser pulse, an FF pulse features a focal plane that moves at a programmable velocity. Numerical simulations of the interaction have been carried out with $5$-$\mathrm{GeV}$ photons colliding head-on with an SFLG laser pulse and with an FF laser pulse featuring a focal plane moving at the speed of light in the same direction as the high-energy photons. The results demonstrate that an FF pulse can transport the produced pairs over a distance more than an order of magnitude longer than that achievable with an SFLG pulse of equal energy and waist, while producing a comparable number of electron-positron pairs.
\end{abstract}

\maketitle

\section{Introduction}

Strong-field quantum electrodynamics (SFQED) provides the theoretical description of electromagnetic processes when they occur in the presence of background electromagnetic fields of amplitudes of the order of the Schwinger critical field $F_{\text{cr}}=m^2/|e|=1.3\times10^{16}~\mathrm{V/cm}=4.4\times10^{13}~\mathrm{G}$ \cite{Ritus:1985vta, Baier_b_1998, DiPiazza:2011tq, Gonoskov:2021hwf, Fedotov:2022ely}. We use natural units with $\hbar=c=\epsilon_0=1$ throughout, such that $\alpha = e^2/(4\pi)\approx 1/137$, and adopt the metric $\eta^{\mu\nu}=\text{diag}(+1,-1,-1,-1)$. The Schwinger critical field corresponds to a laser intensity of $\sim10^{29}~\mathrm{W/cm}^2$. However, the highest peak intensity achieved experimentally to date is several orders of magnitude lower, at $\approx 10^{23}~\mathrm{W/cm^2}$ \cite{Yoon:2021ony} and upcoming facilities are envisaged to exceed this value by a factor of $\sim 5\text{-}10$ \cite{Vulcan_20-20,NSF_OPAL,SEL}. A multi-$\mathrm{GeV}$ electron interacting with a field of comparable intensity can experience an electromagnetic field approaching $F_{\text{cr}}$ in its rest frame. This motivates the study of two fundamental SFQED processes: the emission of a high-energy gamma photon by an electron or a positron, known as nonlinear Compton scattering (NCS), and the decay of a high-energy gamma photon into an electron-positron pair, known as nonlinear Breit-Wheeler pair production (NBWPP), both occurring in the presence of an intense laser pulse. 

The parameter that characterizes the importance of quantum effects in an SFQED process initiated by a photon (electron) with four-momentum $k^{\mu}$ ($p^{\mu}$) is the quantum nonlinearity parameter $\kappa=|e|\sqrt{-(F^{\mu \nu} k_\nu)^2}/m^3$ ($\chi=|e|\sqrt{-(F^{\mu \nu} p_\nu)^2}/m^3$), where $F^{\mu \nu}$ is the electromagnetic field tensor \cite{Ritus:1985vta, Baier_b_1998, DiPiazza:2011tq, Gonoskov:2021hwf, Fedotov:2022ely}. SFQED processes have also been explored experimentally \cite{E144:1996enr, Burke:1997ew, Cole:2017zca, Poder:2017dpw, mirzaie2024, los2024observation} and the production of electron-positron pairs is of particular interest for applications ranging from laboratory astrophysics and tests of fundamental symmetries to studies of antimatter gravity and the characterization of materials (see, e.g., \cite{Vranic2018, He2018}). 

A bunch consisting of electrons and/or positrons focused to a small transverse radius can rapidly diverge during free propagation due to its initial transverse momentum spread. For bunches featuring particles with the same charge, Coulomb repulsion also contributes to the bunch expansion. However, maintaining a tightly focused charged-particle bunch is important for applications including accelerators and compact radiation sources \cite{Esarey2009LWFA}, as well as electron microscopes \cite{Hawkes1972ElectronOptics}. In many such applications, transporting the bunch over a macroscopic distance while maintaining a tight radius is essential. The conventional approach to confinement is based on the use of magnets \cite{Weingartner2011, Andre2018}, and plasma-based techniques have also been developed for guiding charged-particle beams \cite{Pompili2024}. 

Alternatively, a laser pulse may be used to provide such transport. Schemes for macroscopic transport involving all-optical setups have already been proposed as an alternative to magnetic optics \cite{Bialynicki}. This can be realized with axicon-focused Bessel or conventional pulses \cite{Mellado2006}. It was also recently shown that all-optical transport of charged particles could be achieved with flying-focus (FF) pulses having $\ell=1$ orbital angular momentum (OAM) \cite{Formanek:2023zia}. FF pulses feature a controllable focal-plane velocity and an extended line focus, which allow the peak laser intensity to propagate over distances much longer than the Rayleigh length \cite{Sainte-Marie_2017, Froula_2018, Turnbull_2018}. The Rayleigh length is the longitudinal distance from the focal plane at which the peak intensity drops to half of its value at the focal plane. Because of these features, FF pulses have been used to study various phenomena in SFQED, namely, NCS, NBWPP, vacuum birefringence, and depletion of the background field \cite{DiPiazza:2020wxp, Formanek2025, Formanek:2023mkx, Rahman2026FFNBWPP, Adamo_2025}. There have been conceptual proposals for the demonstration of FF pulses using axiparabolas paired with an echelon \cite{Palastro:2020gcl,  pigeon2024ultrabroadband}, nonlinear optical processes \cite{simpson2020nonlinear, simpson2022spatiotemporal}, and plasma optics \cite{Li_2024}. Experimental demonstrations of FF pulses have used chromatic optics \cite{Froula_2018, Turnbull_2018, Jolly:2020, Kabacinski2023, gerstmayr2026} and axiparabola-based optics, with \cite{pigeon2024ultrabroadband} or without \cite{smartsev2019axiparabola, Arrowsmith_2026} an echelon.

Here, we present a single scheme for both pair production via NBWPP from a multi-GeV photon beam and subsequent pair transport over millimeter-scale distances using an all-optical setup involving an FF pulse with $\ell=1$ OAM. Our simulations show that an FF pulse can transport the produced charged particles over distances more than an order of magnitude longer than those achievable with a stationary-focus Laguerre-Gaussian (SFLG) pulse of equal energy and waist, while producing a comparable number of electron-positron pairs from the same high-energy photon beam. We consider an initial high-energy photon beam to directly investigate NBWPP and the subsequent confinement of the produced pairs without the additional stage of photon emission by primary electrons. This approach is also of interest for applications requiring charge-neutral electron-positron beams, such as the investigation of pair-plasma instabilities relevant to astrophysical environments~\cite{Sarri:2015jyr,Sarri2017}.

Below we will investigate NBWPP within the locally constant field approximation (LCFA) \cite{Ritus:1985vta, Baier_b_1998, DiPiazza:2011tq, Gonoskov:2021hwf, Fedotov:2022ely}. The LCFA is valid as long as the formation length for NBWPP is much smaller than the central wavelength of the laser pulse $\lambda_0=2\pi/\omega_0$, where $\omega_0$ is its central angular frequency. In general, this condition is satisfied when the classical nonlinearity parameter $\xi_{\mathrm{peak}}=|e|E_{\mathrm{peak}}/m\omega_0$, with $E_{\mathrm{peak}}$ being the amplitude of the laser electric field, is much larger than unity and when $\xi_{\mathrm{peak}}^3\gg\kappa_{\mathrm{peak}}$ \cite{Ritus:1985vta, Baier_b_1998, DiPiazza:2011tq, Gonoskov:2021hwf, Fedotov:2022ely}, where $\kappa_{\mathrm{peak}}$ is the peak value of $\kappa$. The LCFA is particularly useful because within this approximation the probabilities of SFQED processes in a constant crossed field can be employed as a starting point to compute the same probabilities for an arbitrary electromagnetic field. A constant crossed field $(\bm{E},\bm{B})$ is independent of both space and time, and satisfies the conditions $|\bm{E}|=|\bm{B}|$ and $\bm{E}\cdot\bm{B}=0$ \cite{Ritus:1985vta, Reiss:1962nhe, Baier_b_1998}.

The paper is organized as follows. In Sec.~\ref{sec:Fields}, we present the equations describing the FF beam with $\ell=1$ OAM. In Sec.~\ref{sec:transport}, we compare the transport lengths of the FF and SFLG pulses. In Sec.~\ref{sec:PoEW}, we compare the pair generation and transport for two pulses at equal energy and waist size. In Sec.~\ref{sec:PoEI}, we compare the pair generation and transport for two pulses at equal energy and equal peak intensity. In Sec.~\ref{sec:Intermediate}, we compare the pair generation and transport for intermediate pulse parameters between the previous two cases. In Sec.~\ref{sec:discussion}, we discuss the potential applications of the presented scheme. In Sec.~\ref{sec:conclusion}, we summarize the main conclusions of the paper. 

\section{Four-vector potential for beams with $\ell=1$ OAM}
\label{sec:Fields}
We work in the Lorenz gauge throughout, in which the four-vector potential of the FF beam satisfies the condition $\partial_\mu A_F^\mu=0$ with the additional constraint $A_{0,F}=-A_{z,F}$. Here, the term ``beam'' refers to a field with infinite temporal and longitudinal extent. In the case of an FF beam with $\ell=1$ OAM, linearly polarized along the $y$-direction, propagating along the positive $z$-axis, and with the focus propagating towards the negative $z$-direction at the speed of light, the components of the four-potential are \cite{Formanek:2023zia}
\begin{align}
		A_{y,F} = & \mathcal{A}_{0,F} \frac{\sqrt{2} \sigma_{0,F} r}{\sigma_\eta^2}e^{-r^2/\sigma_\eta^2}\cos [\Psi_{0,0}(\eta,\eta_0)], \label{eq:potentialFFAy}\\
		A_{0,F} = & \mathcal{A}_{0,F} \frac{\sigma_{0,F} r}{\sqrt{2}\omega_0\sigma_\eta^2}e^{-r^2/\sigma_\eta^2} \notag \\		 &\times \left(\frac{2y}{\sigma_{0,F} \sigma_\eta}\sin [\Psi_{0, 1}(\eta , \eta_0)] - \frac{1}{r} \cos [\Psi_{1,0}(\eta, \eta_0)]\right), \label{eq:potentialFFA0}
\end{align}
where the phase $\Psi_{a,b}(\eta,\eta_0)$ is defined as
\begin{equation}
\begin{split}
\label{eq:phase}
	\Psi_{a,b}(\eta,\eta_0) = &\omega_0 \phi - \frac{r^2}{\sigma_\eta^2}\frac{\eta}{\eta_0}+(1-a)\theta \\
	&+(2+b)\arctan\left(\frac{\eta}{\eta_0}\right), 
\end{split}
\end{equation}
with $a$ and $b$ determining the coefficients of the azimuthal phase and the Gouy phase, respectively. In the above equations, $\mathcal{A}_{0,F}$ determines the amplitude of the four-potential and $\sigma_{0,F}$ denotes the waist, both for the FF pulse. We also utilize the light-cone coordinates $\phi=t-z$ and $\eta=t+z$, where $r=\sqrt{x^2+y^2}$ is the radial distance from the $z$-axis and $\theta=\arctan(y,x)$ is the azimuthal angle in cylindrical coordinates. The Rayleigh length $\eta_0$ and the spot size $\sigma_\eta$ for the FF pulse are
\begin{equation}
    \eta_0 = \omega_0 \sigma_{0,F}^2, \quad \sigma_\eta = \sigma_{0,F} \sqrt{1+\frac{\eta^2}{\eta_0^2}}.
\end{equation}
Note that the amplitude of the four-vector potential decays exponentially at large radial distances and asymptotically follows an inverse-square decay along $z$ at fixed time and transverse position.

Concerning the SFLG beam, it is also assumed to be linearly polarized along the $y$-axis and to propagate along the positive $z$-direction. One can obtain the transverse components of the four-potential for the SFLG beam with $\ell=1$ OAM, within the paraxial approximation, from the above expressions by replacing $\mathcal{A}_{0,F}\to\mathcal{A}_{0,G}$, $\eta\to z$, $\eta_0\to z_0$, and $\sigma_{0,F}\to\sigma_{0,G}$, where $z_0=\omega_0\sigma_{0,G}^2/2$ is the Rayleigh length of the SFLG pulse. Note that for equal waists and wavelengths, the Rayleigh length of the SFLG pulse is half that of the FF pulse, i.e., $\eta_0=2z_0$. In the Lorenz gauge with $A_{z,G}=0$, this gives
\begin{align}
		A_{y,G} &=  \mathcal{A}_{0,G} \frac{\sqrt{2} \sigma_{0,G} r}{\sigma_z^2}e^{-r^2/\sigma_z^2}\cos [\Psi_{0,0}(z,z_0)], \label{eq:potentialSFLGAy}\\
		A_{0,G} &=  \mathcal{A}_{0,G} \frac{\sqrt{2}\sigma_{0, G} r}{\omega_0\sigma_z^2}e^{-r^2/\sigma_z^2} \notag \\		 &\times \left(\frac{2y}{\sigma_{0,G} \sigma_z}\sin [\Psi_{0,1}(z,z_0)] - \frac{1}{r} \cos \left[\Psi_{1,0}(z, z_0)\right]\right). \label{eq:potentialSFLGA0}
\end{align}
Note that the amplitudes of $A_{y,F}$ and $A_{y,G}$ reach their maxima at $\eta=0$ and $z=0$, respectively, in both cases at the radial position $r=r_{0,L}=\sigma_{0,L}/\sqrt{2}$, where $L=F$ and $L=G$ denote the FF and SFLG pulses, respectively (the maximum value of $A_{y,L}$ is $\exp(1/2)$ times smaller than $\mathcal{A}_{0,L}$). From this point onward, the two arguments of the functions $\Psi_{i,j}$ will be omitted for notational simplicity as they can be inferred from the context. From the equations of the potentials, one sees that the focal plane of the FF pulse is at $\eta=t+z=0$ and that it propagates along the negative $z$-direction at the speed of light, whereas the focal plane of the SFLG pulse remains stationary at $z=0$.

After computing the electromagnetic field of the FF beam (see Appendix~\ref{Ptarmigan}), the quantum nonlinearity parameter for a photon located at the focal plane of the FF beam and propagating along the negative $z$-direction is given by
\begin{equation} \label{kappaF}
    \kappa_F = \kappa_{0,F}
    \frac{\sqrt{2}r}{\sigma_{0,F}}
    e^{-r^2/\sigma_{0,F}^2}|\sin \Psi_{0,0}|,
\end{equation}
where we have introduced $\kappa_{0,L}=2|e|\mathcal{A}_{0,L}\omega\omega_0/m^3 \approx 2|e|E_{\mathrm{peak},L}\omega\,\mathrm{exp}(1/2)/m^3$ and where $\omega$ is the photon energy of the incident beam. Here, we have used the relation $E_{\mathrm{peak},L}\approx\mathcal{A}_{0,L}\omega_0\exp(-1/2)$, which holds for both pulses in the limit $\omega_0\sigma_{0,L}\gg1$. For the same collision geometry, the quantum nonlinearity parameter for the SFLG pulse is given to leading paraxial order by 
\begin{equation} \label{kappaG}
    \kappa_G \approx \kappa_{0,G}
    \frac{\sqrt{2}\sigma_{0,G}r}{\sigma_z^2(t)}
    e^{-r^2/\sigma_z^2(t)}|\sin \Psi_{0,0}|,
\end{equation}
where $\sigma_z(t)=\sigma_{0,G}\sqrt{1+t^2/z_0^2}$ along the photon trajectory $z=-t$. Note that for equal waists and amplitude parameters, Eqs.~\eqref{kappaF} and \eqref{kappaG} coincide at $z=t=0$. For both pulses, the peak value of the quantum nonlinearity parameter is given by $\kappa_{\mathrm{peak},L}=\kappa_{0,L}e^{-1/2}$.

 We use the numerical code Ptarmigan~\cite{Blackburn2023}, which simulates particle dynamics and SFQED processes in intense laser pulses. We have written new modules for Ptarmigan to implement the FF and SFLG pulses, both with $\ell=1$ OAM. For details on the implementation, see Appendix~\ref{Ptarmigan}. In the numerical simulations, the electromagnetic fields, for both the FF and the SFLG cases, have been multiplied by a time-envelope function $g(\phi)$ characterized by a pulse length indicated by $\tau_{L}$, such that the total field energy is finite (see Appendix~\ref{Ptarmigan}).
 %within the LCFA approximation. 
% In our simulations, the laser and incident photon beam parameters are provided as inputs, from which we obtain the resulting spectra of electrons, positrons, and gamma photons.

\section{Transport length in an SFLG pulse and in an FF pulse}
\label{sec:transport}
In the present paper, we study the production of electron-positron pairs from a photon bunch featuring an initial momentum spread and the subsequent pair transport to a designated target while maintaining a narrow transverse radius. For our purposes, two setups with the same source-to-target distance and pair yield are considered to be equivalent, provided that the produced pairs remain similarly confined, regardless of where the photons decay within the laser field. 

\begin{figure}
	\begin{center}
		\includegraphics[width=\linewidth]{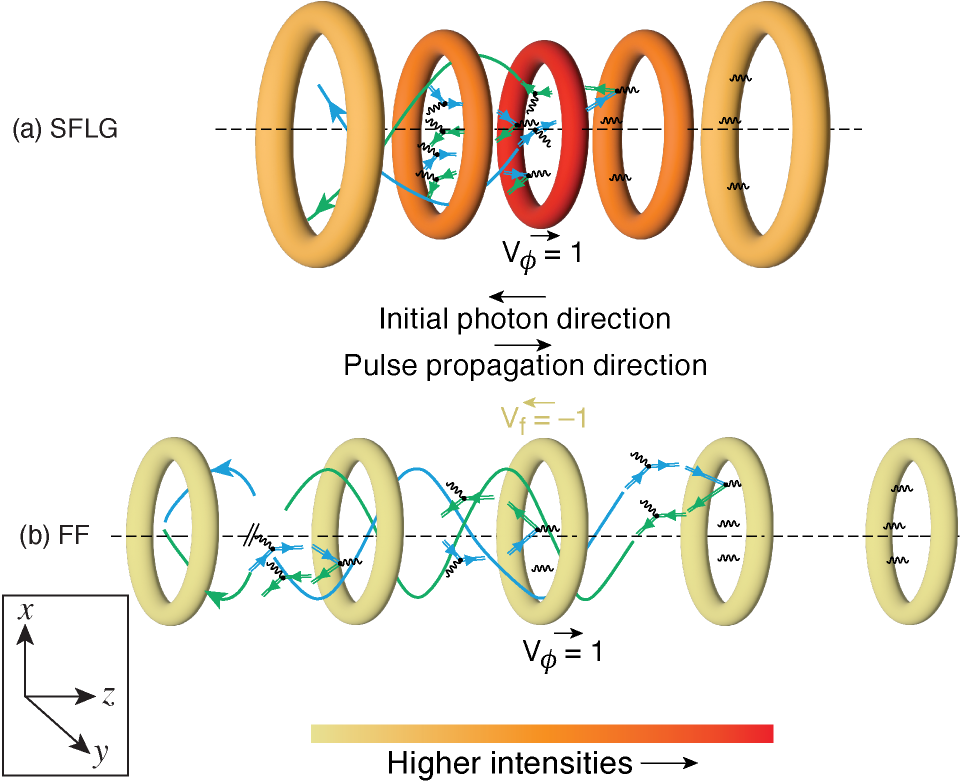}
	\end{center}
        \vspace{-0.6cm}
	\caption{Schematic of an all-optical setup for NBWPP and subsequent confinement, in which a high-energy photon beam (black, horizontal wavy lines) collides head-on with (a) an SFLG pulse and (b) an FF pulse. The focal plane of the SFLG pulse is fixed, while that of the FF pulse moves at the speed of light oppositely to the phase velocity $v_{\phi}$ ($v_f=-1$, while $v_{\phi}=1$). The line break emphasizes that the FF pulse is much longer than the SFLG pulse. The electrons (green lines) and positrons (blue lines) continue to oscillate and emit photons via NCS.} 
    \label{schematic}
\end{figure}

We consider the setup shown schematically in Fig.~\ref{schematic}, 
where an $\ell=1$ OAM laser pulse collides head-on with a high-energy photon beam to both produce pairs and subsequently transport them within a transverse radius using the ponderomotive force of the pulse. We compare two laser pulses with the same energy: a conventional SFLG pulse (part (a)) and an FF pulse (part (b)). In Fig.~\ref{schematic}, the conventional SFLG pulse is more intense but shorter than the FF pulse and has a varying spot size as it diffracts along the propagation axis. In contrast, the FF pulse is typically less intense and longer than the SFLG pulse but maintains a fixed spot size equal to the laser waist at its traveling focal plane. The high-energy photons can thus propagate together with the focal plane.

The trapping of the produced pairs can be understood by referring to the classical ponderomotive potential. Neglecting radiative energy losses, we introduce the root-mean-square energy over a laser cycle for either an electron or a positron with initial momentum $\boldsymbol{p}$, defined as $\bar{\varepsilon}_L(r,p_\perp)=\sqrt{\langle \varepsilon_L^2(r,p_\perp)\rangle}=[m^2+p_z^2+p_\perp^2+m^2\xi_L^2(r)/2]^{1/2}$ \cite{Formanek:2023zia}, where $\xi_F(r)=\sqrt{2}|e|\mathcal{A}_{0,F}\sigma_{0,F} r e^{-r^2/\sigma_\eta^2}/(m\sigma_\eta^2)$ and $\xi_G(r)=\sqrt{2}|e|\mathcal{A}_{0,G}\sigma_{0,G} r e^{-r^2/\sigma_z^2}/(m\sigma_z^2)$ for the FF pulse and the SFLG pulse, respectively. For both pulses, we assume that the charged particles are produced inside the local ring of peak intensity when deriving the trapping conditions. To trap a produced charged particle in the FF pulse, the quantity $\bar{\varepsilon}_F(r,p_\perp)$ at the transverse location $r_p$ of pair production must be smaller than the minimum energy required to overcome the ponderomotive barrier, given by  $\bar{\varepsilon}_F(r_{0,F},0)$ at $\eta=0$, i.e., $\bar{\varepsilon}_F(r_p,p_\perp)|_{\eta=0}<\bar{\varepsilon}_F(r_{0,F},0)|_{\eta=0}$, leading to
\begin{equation} \label{eq:pondF}
p_\perp^2 < \frac{m^2}{2}\left[\xi_{\mathrm{peak},F}^2-\xi_F^2(r_p)|_{\eta=0}\right].
\end{equation}
Recall that in general $\xi_{\mathrm{peak}}=|e|E_{\mathrm{peak}}/(m\omega_0)$, which, for each pulse, is now denoted by $\xi_{\mathrm{peak},L}=|e|E_{\mathrm{peak},L}/(m\omega_0)\approx |e|\mathcal{A}_{0,L}\exp(-1/2)/m$. Since the incoming photons counterpropagate with respect to the laser pulse and the produced charged particles are ultrarelativistic and propagate predominantly along the direction of the incoming photons, the condition $\eta=0$ is indeed approximately satisfied by all produced charged particles. 

For the SFLG pulse, however, the charged particles do not necessarily need to overcome the barrier at $z=0$. In fact, by conventionally defining the interaction region as the region from $-z_0$ to $z_0$, the charged particles may escape where the barrier is weakest in the interaction region, i.e., at $z=\pm z_0$. Applying the same trapping criterion, but evaluating the potential barrier at $r=\sqrt{2}r_{0,G}$ and $z=\pm z_0$, we obtain the condition
\begin{equation} \label{eq:pondG}
p_\perp^2 < \frac{m^2}{2}\left[\frac{\xi_{\mathrm{peak},G}^2}{2}-\xi_G^2(r_p)|_{z=z_p}\right],
\end{equation}
where $z_p$ is the $z$ coordinate at which the pair is produced and the factor of $1/2$ multiplying $\xi_{\mathrm{peak},G}^2$ arises because the peak vector potential amplitude decreases by a factor of $\sqrt{2}$ at $z=\pm z_0$.

Laser intensities sufficient to achieve $\kappa\sim1$ for multi-GeV photons can also provide ponderomotive barriers strong enough to confine the produced pairs. For instance, a $5$-GeV photon reaches $\kappa_\mathrm{peak}\approx1$ in a head-on collision with an optical laser pulse with $\lambda_0=0.8~\mu$m and $\xi_\mathrm{peak}=16$. In NBWPP, the produced pairs are predominantly emitted along the direction of the incoming photons. An electron produced with an energy of $2.5$ GeV and a divergence of $1$ mrad has a transverse momentum of $2.5$ MeV, which is below the maximum trapping threshold of $5.8$ MeV for the FF pulse. Moreover, radiative energy losses, which are not included in the above analytical derivations, can further facilitate confinement by reducing the transverse momenta of the produced particles.

Once the produced pairs are confined, their transport is primarily limited by the distance over which they remain within the annular high-intensity region of the laser pulse. The FF pulses considered here are used to provide intensities that allow the photons to remain in the $\kappa_F\sim1$ regime, where they avoid the exponential suppression of the NBWPP rate at $\kappa\ll1$  due to the lower laser field amplitude. For pulses of sufficiently high energy, FF pulses can have pulse lengths more than an order of magnitude greater than the typical Rayleigh lengths of the SFLG pulses. In fact, the longitudinal extent of the focused region of SFLG pulses is limited by their Rayleigh lengths, whereas FF pulses have no such limitation because their foci can copropagate with a photon or an ultrarelativistic charged particle over macroscopic distances. For this reason, in the simulations, we set the pulse length of the SFLG pulses to
\begin{equation} \label{tauSFG}
\tau_{\text{G}}=2\omega_0 \sigma_{0,\text{G}}^2.
\end{equation}
This corresponds to four Rayleigh lengths and allows a counterpropagating photon beam to interact with the focused, high-intensity region of the pulse over a distance of about two Rayleigh lengths, i.e., from $z=z_0$ to $z=-z_0$. Although longer SFLG pulses could extend the interaction length, they would also reduce the peak intensity at fixed pulse energy. Furthermore, away from the focal plane, the increasing spot size reduces the local field strength experienced by the photons and charged particles. Thus, increasing the SFLG pulse length beyond this choice would not necessarily improve the overall pair yield and transport. 

The pulse energy $U$, the average power $\mathcal P_{\mathrm{avg},L}$ and the pulse length $\tau_{L}$ for both FF and SFLG pulses are related via the formulas \cite{Formanek:2023zia}:
\begin{align}
    U =& \mathcal{P}_{\mathrm{avg},L} \tau_L, \label{eq:U}\\ 
    \mathcal{P}_{\mathrm{avg},L} =& \frac{\pi}{4} \mathcal{A}_{0,L}^2\omega_0^2\sigma_{0,L}^2.\label{eq:P}
\end{align} 
Using Eqs.~\eqref{tauSFG}--\eqref{eq:P}, the corresponding waist of an SFLG pulse is given by 
\begin{equation} \label{waistSFG}
        \sigma_{0,\text{G}}=\left(\frac{2U}{\pi \mathcal{A}_{0,G}^2\omega_0^3}\right)^{1/4}.
\end{equation}

A counterpropagating charged particle produced within the annular intensity maximum can remain confined if it satisfies the trapping criterion in Eqs. (\ref{eq:pondF}) and (\ref{eq:pondG}), and it can be transported approximately over a length of
\begin{equation} \label{eq:Ltr}
    L_{\mathrm{tr},L}\equiv\tau_{L}/2
\end{equation}
by the laser field. Note that $L_{\mathrm{tr},L}$ represents an upper limit for the distance over which a charged particle can be transported along the $z$-axis. The actual transport distance of a confined particle depends on where it is produced within the pulse and its subsequent longitudinal velocity. In practice, simulations show that particles produced early in the interaction can be transported over distances close to $L_{\mathrm{tr},L}$. However, deviations from this estimate are more pronounced for the higher-intensity SFLG pulses considered here. In general, significant deviations of the longitudinal velocity from $-1$ can occur for $\xi_{\mathrm{peak},L}\sim\gamma$, where $\gamma$ is the Lorentz factor of the charged particle. Although particles produced later in the interaction generally travel shorter distances, those produced early must still be transported over nearly the entire source-to-target distance. Thus, $L_{\mathrm{tr},L}$ provides a useful measure of the achievable source-to-target distance. Note that most pairs are likely to be produced at the focal plane $z=0$ for the SFLG pulse, whereas they are somewhat uniformly produced throughout the co-propagation with the FF pulse.

\begin{figure}
	\begin{center}
		\includegraphics[width=\linewidth]{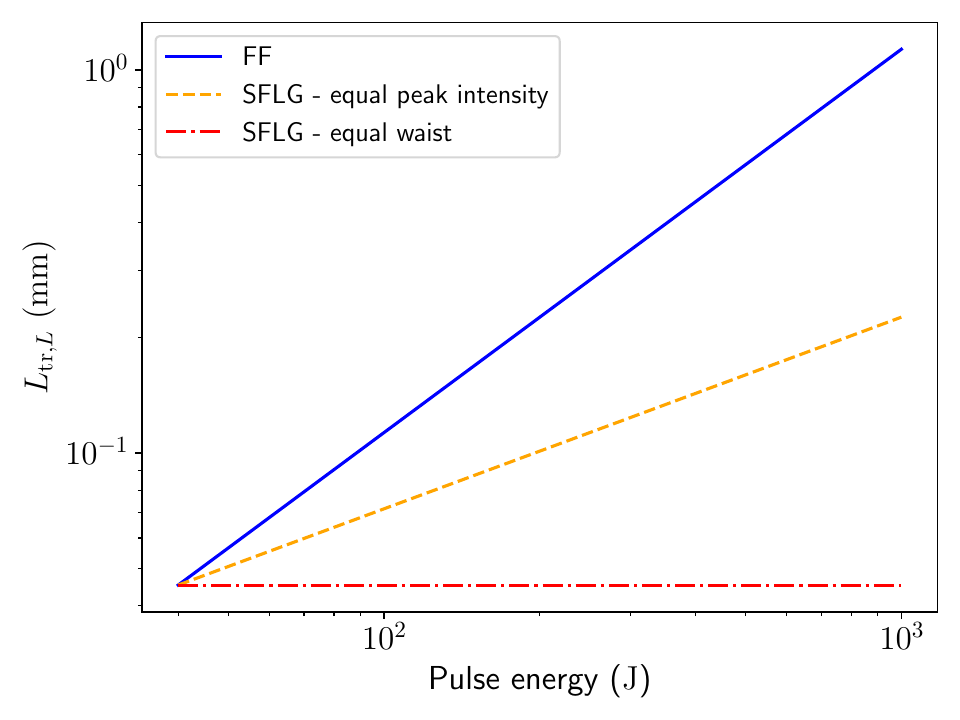}
	\end{center}
       \vspace{-0.8cm}
	\caption{Comparison of the transport length $L_{\mathrm{tr},L}$ for FF pulses with $\xi_{\mathrm{peak},F}=16$ and $\sigma_{0,F}=2.4~\mu\mathrm{m}$ and two SFLG configurations: one with the same peak intensity as the FF pulses and the other with the same waist.}
    \label{Motivation}
\end{figure}

The wavelength of all pulses is set to $\lambda_0=0.8~\mu$m, and the waist of the FF pulse will always be set to $\sigma_{0,F}=3\lambda_0=2.4~\mu$m, both of which are commonly available. The waist of an $\ell=1$ OAM pulse should be somewhat larger than the transverse radius of the charged-particle bunch it transports. For the transport-length comparison in Fig.~\ref{Motivation}, 
the FF pulses and the equal-peak-intensity SFLG pulses have $\xi_{\mathrm{peak},L}=16$. We choose $\xi_{\mathrm{peak},F}=16$ so that $\kappa_{\mathrm{peak},F}\sim1$ for the $5~\mathrm{GeV}$ photons considered here.

As shown in Fig.~\ref{Motivation}, $L_{\mathrm{tr},F}$ for an FF pulse (blue solid line) is compared with two types of SFLG pulses: one with the same peak intensity as the FF pulse but with an increasing waist for increasing laser energies (yellow dashed line) and one with the same waist as the FF pulse but with increasing intensity for increasing laser energies (red dash-dotted line). $L_{\mathrm{tr},L}$ increases with energy for the FF pulses and the equal-peak-intensity SFLG pulses, while it stays fixed at $45~\mu\mathrm{m}$ for the equal-waist SFLG pulses. For a $1~\mathrm{kJ}$ FF pulse, this choice also gives $L_{\mathrm{tr},F}\approx1~\mathrm{mm}$. The FF pulses thus offer the greatest achievable transport lengths among the configurations considered. The linear (square-root) dependence of the transport length on the pulse energy for the FF (equal-peak-intensity SFLG) pulses follows directly from Eqs.~\eqref{tauSFG}--\eqref{eq:Ltr}.

Figure \ref{Motivation} illustrates the advantage of the FF pulse in terms of transport length but does not provide information about the corresponding pair yields. Two questions naturally arise: Can a much longer FF pulse produce a number of pairs comparable to that produced by a much more intense SFLG pulse of equal energy and waist? How do the numbers of produced and confined pairs compare when the two pulses have equal energy and peak intensity? These questions are investigated numerically in the following section.

\section{Numerical results}
In this section, we present numerical results that show the advantage of using an FF pulse as compared to an SFLG pulse to produce and transport electron-positron pairs (in Appendix~\ref{broaduniform}, we also present benchmark calculations of pair production). In all simulations presented in this section, the laser wavelength is fixed at $\lambda_0=0.8~\mu\mathrm{m}$. Except for the snapshots shown in Fig.~\ref{time evolve}, all numerical results presented in this section, including the normalized emittance, are evaluated when all the produced charged particles have ceased interacting with the laser pulse. 

We consider three different situations. First, motivated by the generation and transport of electron-positron beams with small transverse dimensions, we compare FF and SFLG pulses with equal energies and waists. Second, to compare the two configurations under conditions of equal peak pair-production rates, we consider pulses with equal energies and peak intensities. Finally, we investigate intermediate cases in which the SFLG pulse has a larger waist than the FF pulse but a higher peak intensity. In all cases, we define a charged particle as confined if, after the interaction of the laser with all the charged particles, it is located within the radius of confinement in the transverse plane, defined as $r_{c,L}=0.75\sigma_{0,L}$, which allows for a small tolerance beyond the radius of peak intensity $r_{0,L}=\sigma_{0,L}/\sqrt{2}$.

\subsection{Pulses of Equal Waist Size}
\label{sec:PoEW}

The initial photon bunch considered in this subsection has Gaussian energy, angular, and spatial distributions, with a mean photon energy of $\langle\omega\rangle=5~\mathrm{GeV}$ and a standard deviation of $0.1~\mathrm{GeV}$, an rms angular divergence of $1~\mathrm{mrad}$ in each transverse direction, and spatial standard deviations of $0.5~\mu\mathrm{m}$ in each transverse direction and $2.5~\mu\mathrm{m}$ in the longitudinal direction. The photon bunch propagates along the negative $z$-axis.

The laser-pulse parameters considered in this subsection are as follows: waist $\sigma_{0,L}=2.4~\mu\mathrm{m}$ and pulse energy $U=0.5$ or $1~\mathrm{kJ}$. The SFLG pulse duration is fixed at $\tau_G=300~\mathrm{fs}$, while the FF pulse duration is varied over the range $\tau_F/\tau_G=5$–$45$ by adjusting its peak intensity at fixed pulse energy. The corresponding nonlinearity parameters are $\xi_{\mathrm{peak},G}=56$--$79$ and $\kappa_{\mathrm{peak},G}=3.3$--$4.7$ for the SFLG pulses, and $\xi_{\mathrm{peak},F}=8.4$--$36$ and $\kappa_{\mathrm{peak},F}=0.50$--$2.1$ for the FF pulses.

The equal-waist comparison allows us to investigate whether the FF pulse can maintain a comparable pair yield despite its substantially lower peak intensity, while transporting the produced charged particles over a much longer distance within the same radius of confinement. The photon-beam energy and spatial dimensions are chosen based on typical LWFA electron beams, from which similar photon beams may be produced through inverse Compton scattering. With the chosen laser waist, $>99\%$ of photons have initial $r<r_{c,L}=0.75\sigma_{0,L}=1.8~\mu\mathrm{m}$. While, in theory, it is possible to shrink the waist of the SFLG pulse, this comes at the expense of a quadratic reduction in $L_{\mathrm{tr},G}$ as well as producing some pairs with $r>r_{c,L}$.

\begin{figure*}
    \centering
    \begin{tabular}{cccc}
        \includegraphics[width=0.23\textwidth]{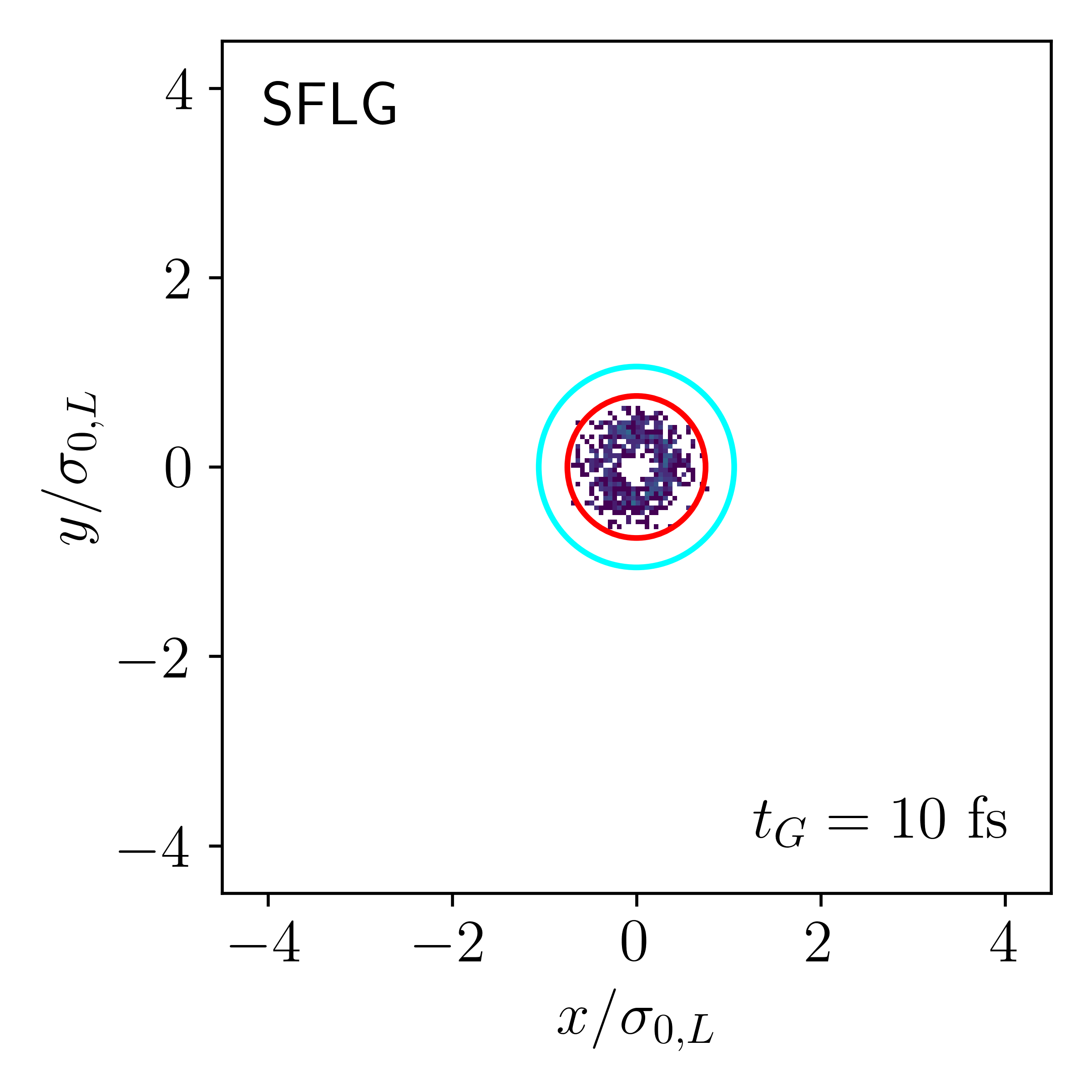} &
        \includegraphics[width=0.23\textwidth]{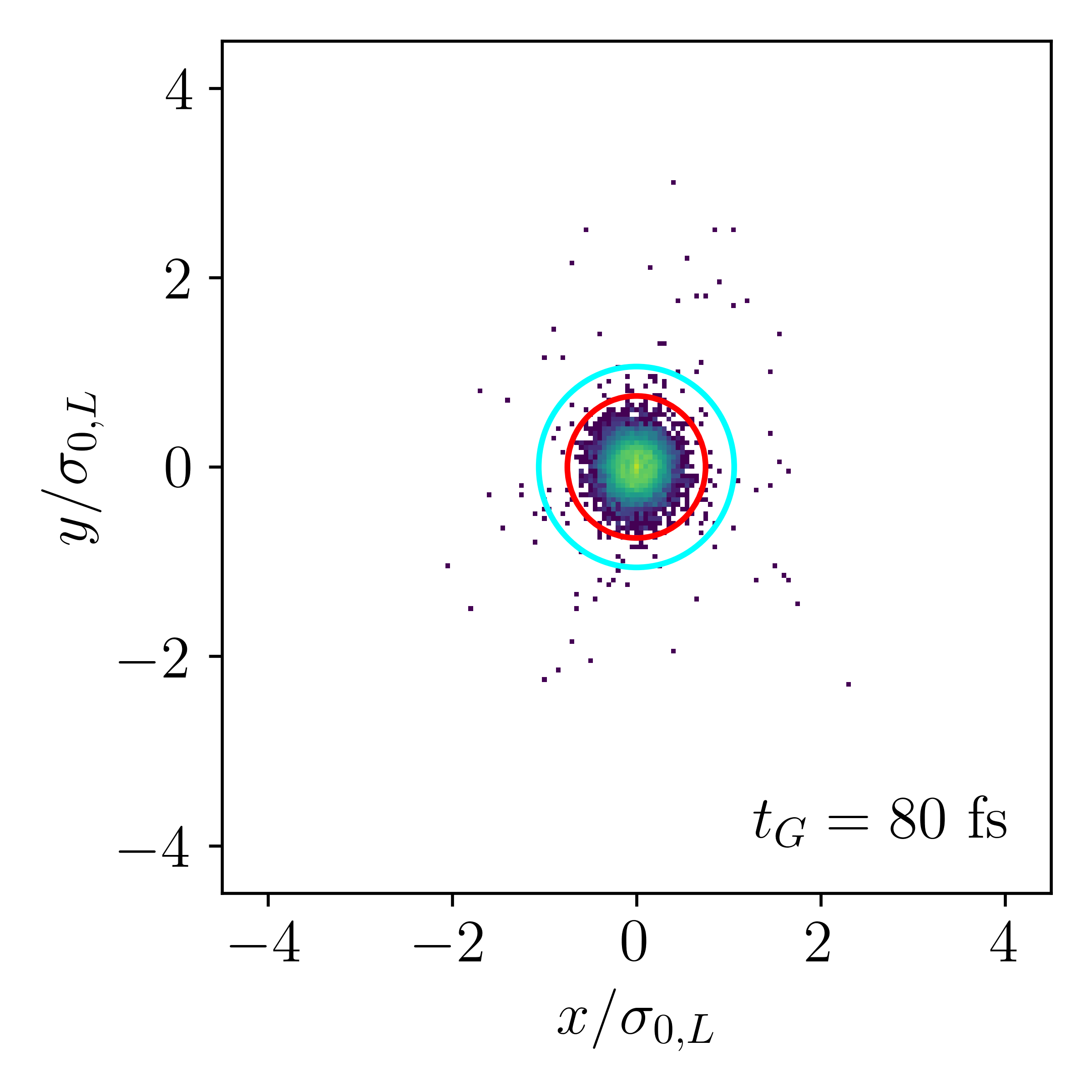} &
         \includegraphics[width=0.23\textwidth]{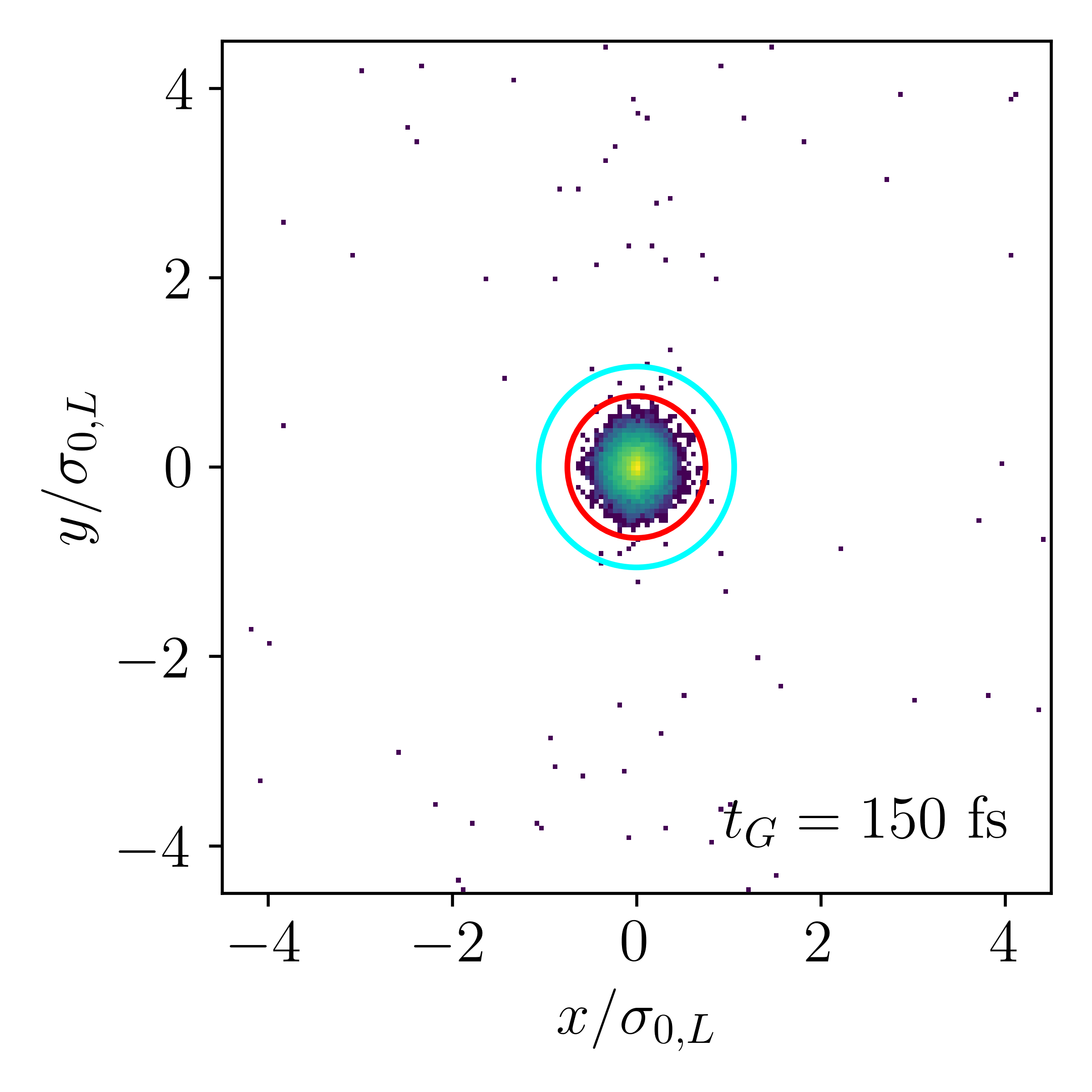} &
          \includegraphics[width=0.23\textwidth]{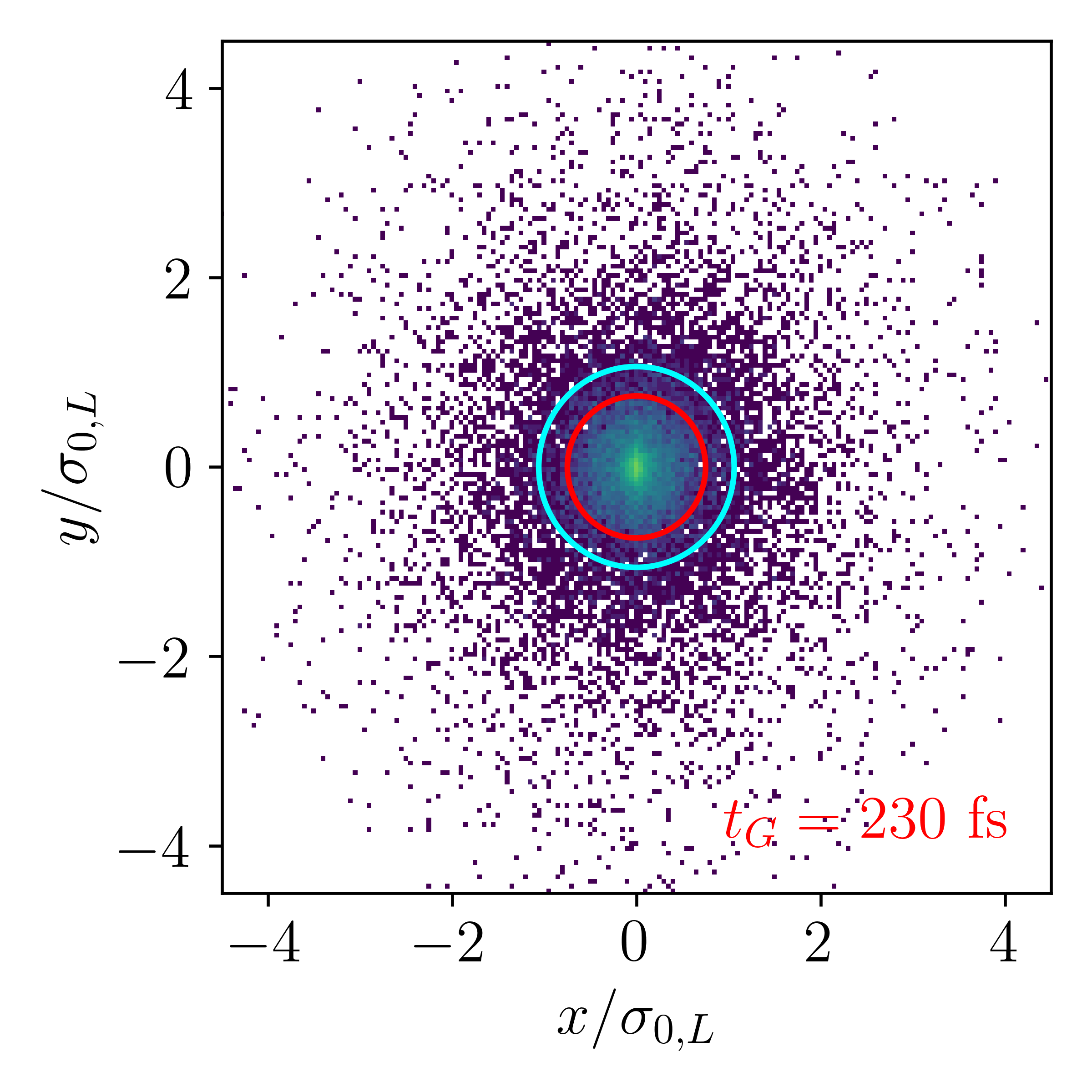} \\

        \includegraphics[width=0.23\textwidth]{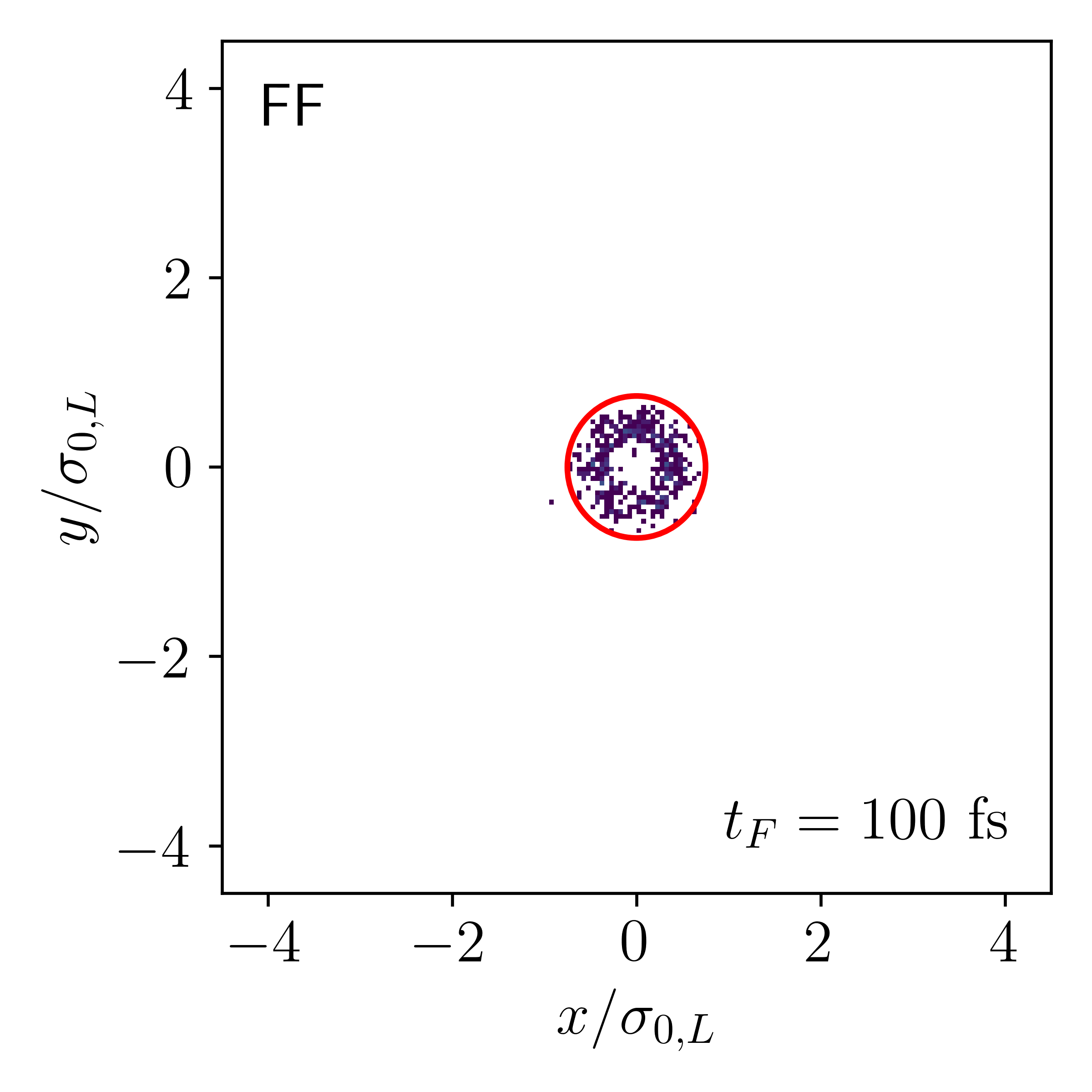} &
        \includegraphics[width=0.23\textwidth]{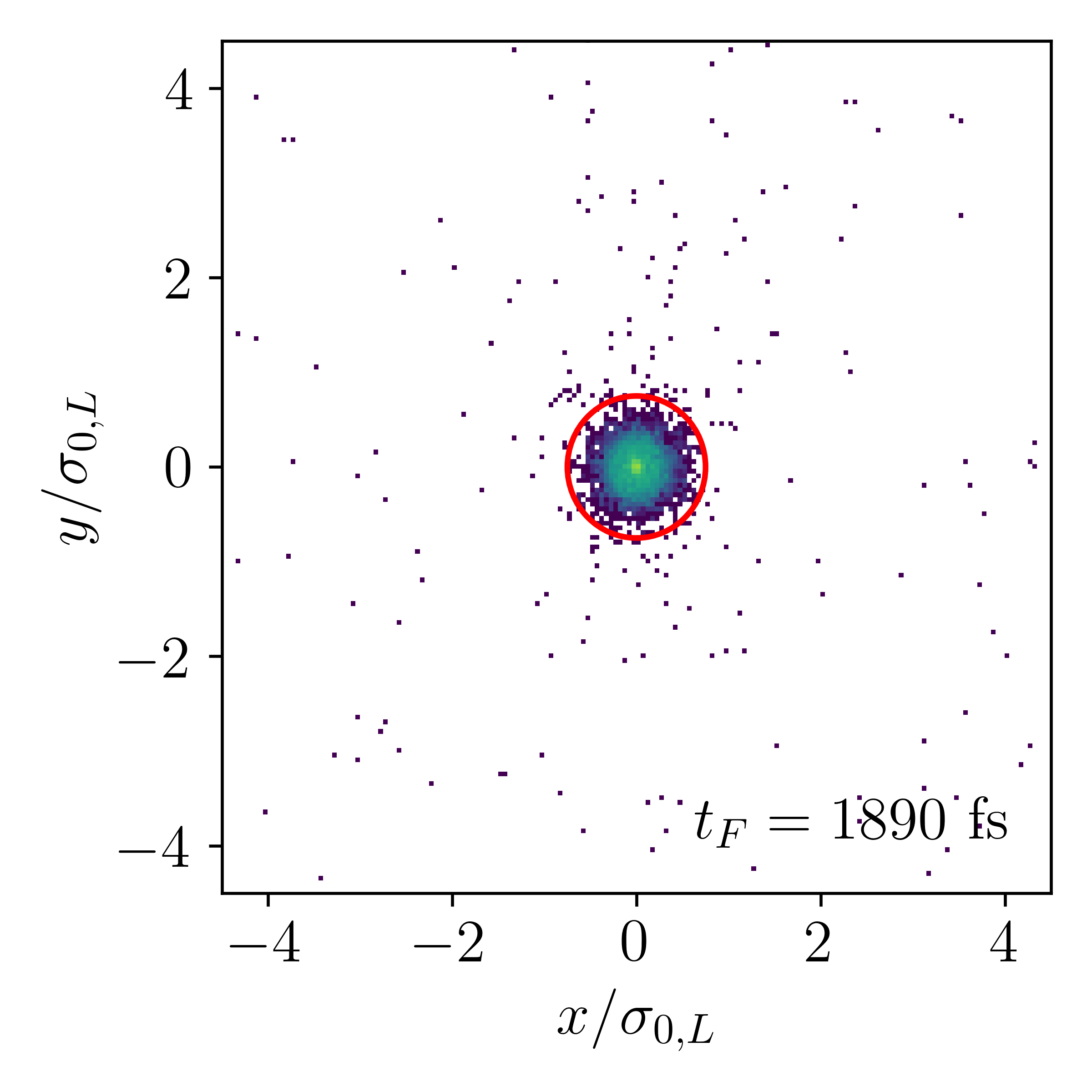} &
        \includegraphics[width=0.23\textwidth]{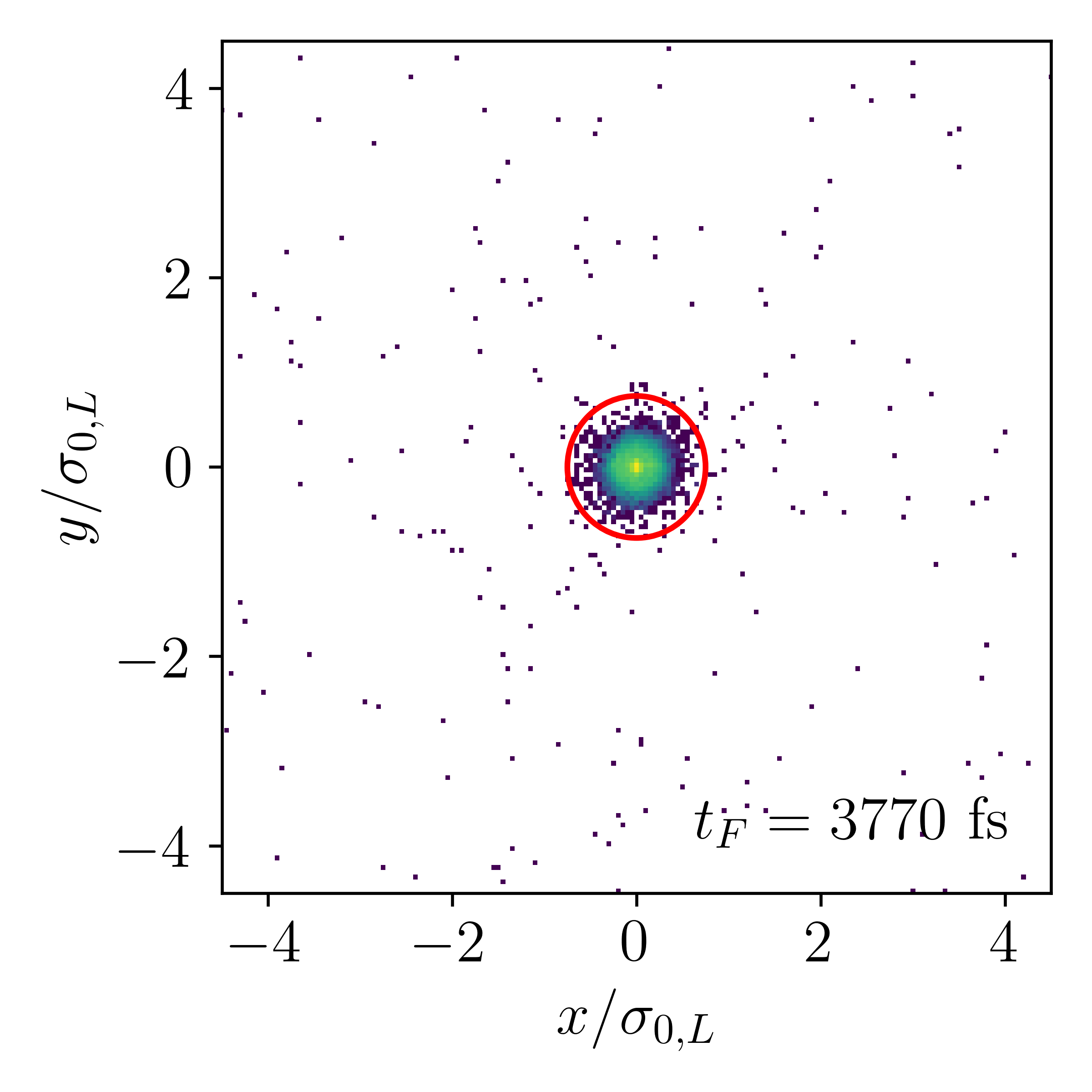} &

        \includegraphics[width=0.23\textwidth]{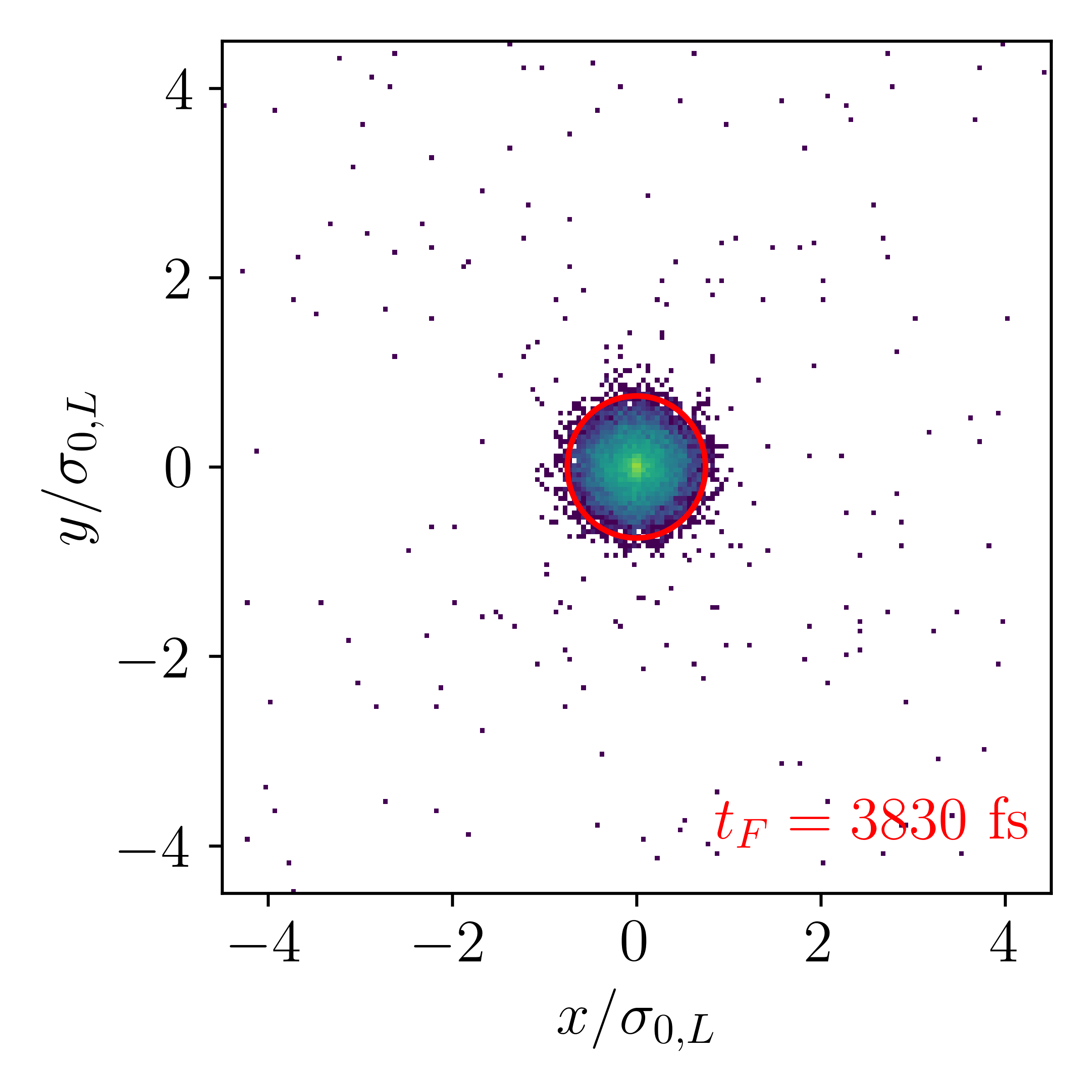}
        \\
            
    \end{tabular}
    \includegraphics[width=0.3\textwidth]{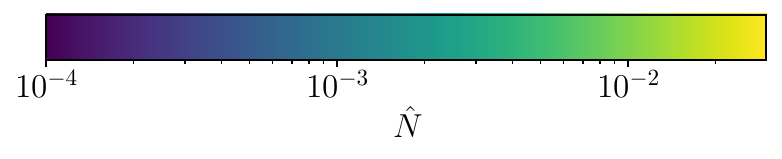}
    \vspace{-0.5cm}
    \caption{Snapshots of the transverse position distribution of charged particles produced by the SFLG pulse (top row) and by the FF pulse (bottom row). The color scale indicates half the number of charged particles per initial photon in each spatial bin. Here, $t_L=0$ is the lab-frame time at which the photon-beam center enters the laser pulse. From left to right, the snapshots correspond to an early stage of the interaction; the photon-beam center coinciding with the pulse center; the instant just before the photon-beam center enters the ramp-off region; and the later instant corresponding to the end of the interaction with all charged particles. The corresponding $\hat{N}_\pm$ values are $(0.061,~0.83,~1.0,~1.0)$ for the SFLG pulse and $(0.034,~0.48,~0.78,~0.78)$ for the FF pulse. The red circle denotes $r=r_{c,L}$ for both pulses, while the cyan circle denotes $r=\sqrt{2}\,r_{c,G}$, corresponding to the larger local spot size of the SFLG pulse at $z=\pm z_0$. Both pulses have $U=1~\mathrm{kJ}$ and $\sigma_{0,L}=2.4~\mu\mathrm{m}$.}
        \label{time evolve}
\end{figure*}

To demonstrate pair production and subsequent confinement, we start by looking at a specific case in Fig.~\ref{time evolve},
where both pulses have an energy of $1~\mathrm{kJ}$ and the FF pulse is more than an order of magnitude longer, with $L_{\mathrm{tr},F}$ of about $1~$mm. We adopt the notation that $\hat{N}_\pm$ represents the number of produced pairs per one primary photon and $\hat{N}$ represents half of the number of charged particles per one primary photon, without distinguishing between electrons and positrons. While $\hat{N}=\hat{N}_{\pm}$ for the entire produced population, the distinction is useful when considering subsets of charged particles, such as those that remain confined.

Figure~\ref{time evolve} shows the time evolution of the transverse distribution of pairs produced in the photon-laser collision. In both simulations, most photons are within the ring of peak intensity right before entering the pulse. The top row shows the simulation with an SFLG pulse and the bottom row shows the simulation with an FF pulse. The SFLG pulse has nonlinearity parameters $\xi_{\mathrm{peak},G}= 79$, $\kappa_{\mathrm{peak},G} = 4.7$ with pulse length $\tau_G=300~\mathrm{fs}$ whereas the FF pulse has $\xi_{\mathrm{peak},F}=16$, $\kappa_{\mathrm{peak},F} = 0.94$ and pulse length $\tau_F=25\tau_G= 7500~\mathrm{fs}$. In the leftmost plot of both rows in Fig.~\ref{time evolve}, there is a noticeable hole in the center for both pulses, which is due to the field being relatively weak near $r=0$, such that only few pairs are produced in that region. The red rings indicate the radius $r_{c,L}=0.75\sigma_{0,L}$ for both pulses. In the top row, an additional cyan ring indicates the radius obtained by replacing the waist in the definition of $r_{c,G}$ with the local spot size at one Rayleigh length from the focal plane. There, the local spot size of the SFLG pulse is larger than its waist by a factor of $\sqrt{2}$, and the corresponding radial position is $\sqrt{2}\,r_{c,G}$.

\begin{figure}
	\begin{center}
		\includegraphics[width=\linewidth]{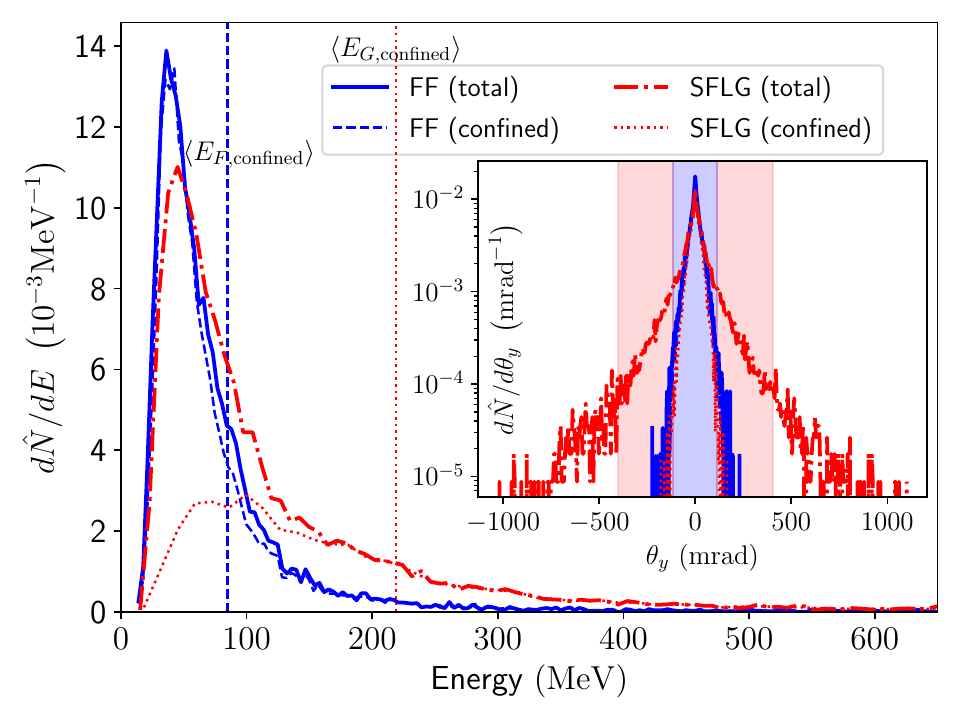}
	\end{center}
    \vspace{-0.8cm}
	\caption{Energy distribution of the charged particles at the end of the interaction for the same pulses as in Fig.~\ref{time evolve}. The vertical lines indicate the average energies of the confined charged particles. The inset shows the angular distribution along the laser polarization axis ($\theta_y$ is the angular divergence along this axis). The total and confined angular distributions for the FF pulse nearly overlap. The shaded regions extend three standard deviations on either side of the mean of the angular distributions of all charged particles for the SFLG (red and blue regions combined) and FF (blue region only) pulses.} 
    \label{EnergyAngular}
\end{figure}

The following description applies to both pulses: the produced pairs have energies in the multi-$\mathrm{GeV}$ regime and may undergo NCS while they keep oscillating inside the field. The produced charged particles then lose most of their energy through radiation reaction down to energies of tens to hundreds of MeV (see Fig.~\ref{EnergyAngular}). In this lower-energy regime, their dynamics are predominantly classical and can be described by the Landau-Lifshitz equation \cite{Landau1975}. Radiative cooling reduces the energy of the pairs, allowing the ponderomotive force to push them inwards and fill up the hole at the center of the pulse. More pairs keep forming as time goes on, and almost all the pairs remain trapped inside the pulse, as shown in the third plot from the left in each row. 

Due to its much higher intensity, the pairs' angular distribution for the SFLG pulse features a larger angular spread, consistent with the characteristic scaling $\theta\sim m\xi_{\mathrm{peak},L}/\varepsilon$ along the polarization direction of the laser \cite{Ritus:1985vta, Baier_b_1998, DiPiazza:2011tq, Gonoskov:2021hwf, Fedotov:2022ely}. In both cases, radiation losses reduce the particle energies from the GeV range to tens or hundreds of MeV, thereby increasing the characteristic angular scale from a few milliradians to tens or even hundreds of milliradians. The angular distribution along the polarization axis is shown in the inset of Fig.~\ref{EnergyAngular}.  
The standard deviation of $\theta_y$ for all charged particles produced by the SFLG pulse is $130~\mathrm{mrad}$, which is $3.5$ times that for the FF pulse $(37~\mathrm{mrad})$. Nevertheless, the angular distributions cannot be directly inferred from the spatial distributions shown in Fig.~\ref{time evolve}. For instance, a particle propagating ballistically at an angle of $37~\mathrm{mrad}$ over $1~\mathrm{mm}$ would acquire a transverse displacement of approximately $37~\mu\mathrm{m}$, far exceeding the radius of peak intensity $r_{0,F}\approx1.7~\mu\mathrm{m}$. However, as illustrated by the trapping conditions derived in Eqs.~\eqref{eq:pondF} and \eqref{eq:pondG}, the ponderomotive force can reverse the radial motion of the charged particles, thereby limiting their transverse displacement. Although these conditions are derived under simplifying assumptions and do not account for the evolution of the particle energies through radiation reaction, they provide a qualitative explanation for the transverse confinement observed in the simulations. Thus, the cylindrical symmetry of the ponderomotive barrier and of the initial photon distribution favors an approximately circular spatial distribution of the confined particles. Some elongation along the polarization direction is, however, visible in the overall spatial distribution in the final snapshot for the SFLG pulse (see the rightmost SFLG panel in Fig.~\ref{time evolve}).

The larger angular divergence of the charged particles in the SFLG pulse is also associated with a $45\%$ larger head-to-tail exit-time difference (83 fs) than in the FF pulse (57 fs). Furthermore, the head of the beam experiences free propagation at greater angles while the tail is still inside the pulse, which leads to a significant fraction of charged particles having $r>r_{c,G}$ for the SFLG pulse, as shown in the rightmost panel of the top row of Fig.~\ref{time evolve} and in Fig.~\ref{EnergyAngular}. Despite the larger pair yield of the SFLG pulse, the broader angular distribution of the produced charged particles (see the inset of Fig.~\ref{EnergyAngular}) leads to a greater loss of confined charged particles. Consequently, at the end of the interaction, the FF pulse retains $30\%$ more confined charged particles ($\hat{N}_{\mathrm{confined}}=0.71$) than the SFLG pulse ($\hat{N}_{\mathrm{confined}}=0.54$).

Since the confined charged particles have similar angular distributions (see the inset of Fig.~\ref{EnergyAngular}) and are located within the same transverse radius $r_{c,L}$ at the end of the interaction, the $\sim30\%$ advantage in confined-particle yield of the FF pulse is expected to persist at a downstream detector with a transverse acceptance radius of approximately $r_{c,L}$.

\begin{figure}
	\begin{center}
		\includegraphics[width=\linewidth]{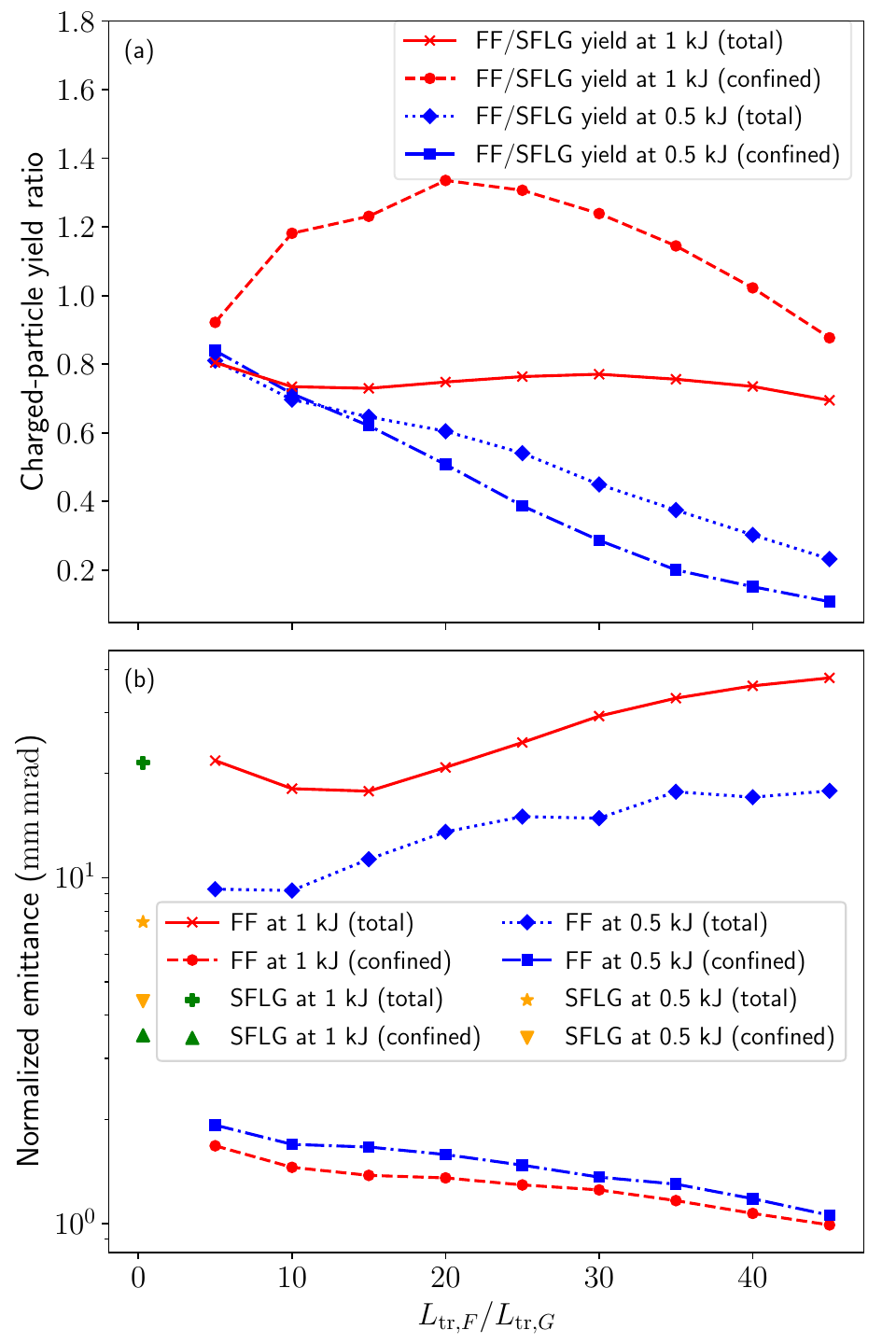}
	\end{center}
       \vspace{-0.8cm}
	\caption{Simulation results comparing longer FF pulses with shorter SFLG pulses of equal energy and waist. The SFLG pulses have $\tau_G = 300~\mathrm{fs}$, while the FF-pulse length is varied at fixed pulse energy, thereby varying $L_{\mathrm{tr},F}/L_{\mathrm{tr},G}$. (a) Ratio of the total and confined charged-particle yields for FF to SFLG pulses. (b) Normalized emittance along the polarization axis. All quantities are evaluated at the end of the interaction.} 
   \label{Comparison}
\end{figure}

Finally, we explore the ability to vary the intensity and the pulse length for the FF pulses at a given energy, in Fig.~\ref{Comparison}.
This allows a level of control over both the number of pairs produced and $L_{\mathrm{tr},L}$, which cannot be achieved with SFLG pulses. The pulse energies are fixed at $1~\mathrm{kJ}$ (red curves) and $0.5~\mathrm{kJ}$ (blue curves). The FF pulses are between $5\times$ and $45\times$ longer than the SFLG pulse. For reference, the SFLG pulse at $1~\mathrm{kJ}$ has $\hat{N}_\pm=1.0$ and $\hat{N}_\text{confined}=0.54$, and the SFLG pulse at $0.5~\mathrm{kJ}$ has $\hat{N}_\pm=0.71$ and $\hat{N}_\text{confined}=0.68$. When the FF pulses at $1~\mathrm{kJ}$ have relatively high intensities, the larger angular spread of the produced charged particles results in the loss of some confined particles. However, when they have relatively low intensities, some photons take longer to decay and, due to their initial angular divergence, can move beyond $r_{c,F}$ in the transverse plane before decaying into pairs, such that the created pair cannot be confined. This results in a peak in the number of confined charged particles at $1~\mathrm{kJ}$.

The results in Fig.~\ref{Comparison}(a) show that an FF pulse with 1 kJ of energy can achieve a $30\%$ enhancement in the confined charged-particle yield compared with the SFLG pulse while having a transport length $L_{\mathrm{tr},F}$ $25$ times greater than $L_{\mathrm{tr},G}$. This corresponds to a transport length of about $1~\mathrm{mm}$, with the FF pulse producing $76\%$ as many pairs as the SFLG pulse.

In our parameter scan, the FF pulse can have a transport length up to $45$ times that of the SFLG pulse, at which point it still produces $69\%$ of the electron-positron pairs produced in the SFLG pulse. We also note that the total number of pairs remains nearly unchanged for FF pulses because the loss in intensity is somewhat balanced by the increase in interaction time. The longer pulse partly compensates for the lower pair-production rate, limiting the decrease in probability, and allows enough time for the photons near the dense center of the Gaussian beam to spread out so they are closer to the ring of peak intensity.

We also show results for $U=0.5~\mathrm{kJ}$, which is typically easier to obtain in the laboratory. At this energy, the FF pulse can still achieve substantially greater transport lengths than the SFLG pulse while retaining a considerable fraction of the pair yield and the number of confined charged particles (see Fig.~\ref{Comparison}(a) for $L_{\mathrm{tr},F}/L_{\mathrm{tr},G}=10$). However, the reduction in pair yield with increasing $L_{\mathrm{tr},F}/L_{\mathrm{tr},G}$ is more pronounced than at $1~\mathrm{kJ}$, owing to the lower values of $\kappa_{\mathrm{peak},F}$ reached by the FF pulse. 

In all cases considered, the confined beam is charge neutral to within $1\%$. There is, in fact, a small probability that an electron or positron produced at $r=r_{0,L}$ will be pushed away while the other charged particle is trapped, owing to possible differences in their initial momenta and subsequent stochastic photon emission.

To characterize the quality of the electron-positron beam, we introduce the normalized emittance $\epsilon$ along the polarization axis as \cite{Floettmann2003Emittance}
% \begin{equation}
%     \varepsilon = \langle\gamma\rangle \sqrt{\langle y^2\rangle\langle \theta_y^2\rangle-\langle y \theta_y\rangle^2},
% \end{equation}
%
\begin{equation}
\label{emitt}
    \epsilon = \frac{1}{m} \sqrt{\langle y^2\rangle\langle p_y^2\rangle-\langle y p_y\rangle^2},
\end{equation}
where $p_y$ is the $y$-component of the particle's momentum and the averages are taken over the charged particles under consideration. The normalized emittance in the $x$-direction is generally somewhat smaller. We note that the smallest normalized emittance for the confined charged particles occurs for the FF pulse for both $0.5$ and $1~\mathrm{kJ}$, as shown in Fig.~\ref{Comparison}(b), and is of the order of $1~\mathrm{mm\,mrad}$. The corresponding SFLG results are shown as isolated markers on the left side of the plot. This is consistent with enhanced radiative cooling from the longer FF pulses, as illustrated by the vertical lines in Fig.~\ref{EnergyAngular}. More generally, over the entire parameter scan, the mean energy of the confined charged particles exhibits a decreasing trend with increasing FF pulse duration, despite the decreasing peak intensity, going from approximately $160$ to $69~\mathrm{MeV}$ ($170$ to $130~\mathrm{MeV}$) for the $1$-kJ ($0.5$-kJ) pulse, remaining considerably lower than that for the corresponding SFLG pulse ($220$ and $240~\mathrm{MeV}$, respectively). Since the charged particles which have $r>r_{c,L}$ early in their trajectories move far away from the confined charged particles in the case of FF pulses, the normalized emittance of all the pairs is significantly larger. However, for applications related to transport, the normalized emittance of the confined charged particles is more relevant and there the FF pulse performs significantly better than the SFLG pulse.

\subsection{Pulses of Equal Peak Intensity}
\label{sec:PoEI}
The initial photon bunch has the same energy and angular distributions as in Sec.~\ref{sec:PoEW}, but with a uniform spatial density, a longitudinal extent of $5~\mu\mathrm{m}$, and a transverse radius of $1.5~\mu\mathrm{m}$ for the FF pulses and $1.5(\sigma_{0,G}/\sigma_{0,F})~\mu\mathrm{m}$ for the SFLG pulses.

The laser-pulse parameters considered in this subsection are as follows: nonlinearity parameters $\xi_{\mathrm{peak},L}=16$ and $\kappa_{\mathrm{peak},L}=0.94$, FF-pulse waist $\sigma_{0,F}=2.4~\mu\mathrm{m}$, and pulse energies ranging from $40~\mathrm{J}$ to $1~\mathrm{kJ}$. The SFLG-pulse waist varies in the range $2.4$–$5.4~\mu\mathrm{m}$ according to Eq.~\eqref{waistSFG}, with the corresponding pulse durations ranging from approximately $300$ to $1500~\mathrm{fs}$ for the SFLG pulses and from $300$ to $7500~\mathrm{fs}$ for the FF pulses.

Using Eqs.~\eqref{eq:U} and \eqref{eq:P}, we can derive a relation between the transport lengths of the FF and SFLG pulses at equal energy and peak intensity:
\begin{equation}
\label{L_F_L_G}
\begin{split}
    L_{\mathrm{tr},F}&=\left(\frac{\sigma_{0,G}}{\sigma_{0, F}}\right)^2L_{\mathrm{tr},G}\\
     &=\frac{L_{\mathrm{tr},G}^2}{\eta_0},
     \end{split}
\end{equation}
which implies an advantage in transport length for an FF pulse over an SFLG pulse with a greater waist. Note that, at fixed peak intensity, $L_{\mathrm{tr},F}$ grows linearly with energy for an FF pulse with a fixed waist, whereas $L_{\mathrm{tr},G}$ grows as the square root of the energy for an SFLG pulse, explaining the relation above.

Furthermore, for a given photon energy and photon-laser collision geometry, FF and SFLG pulses with equal peak intensities have the same peak rate of NBWPP because they have the same $\kappa_{\mathrm{peak},L}$. Increasing the transport length of an SFLG pulse requires increasing its waist, such that a narrow photon bunch centered on the axis would have less and less overlap with the ring of peak intensity. To compensate for the larger waist of the SFLG pulse, the radius of the photon bunch is increased proportionally to $\sigma_{0,G}$. The initial radius is chosen such that the entire photon bunch lies within the ring of peak intensity when both pulses have the same waist, $1.5~\mu\mathrm{m}\lesssim r_{0,L}$. Additionally, this ensures that the radial edge of the photon bunch is near the peak intensity.

\begin{figure}
	\begin{center}
		\includegraphics[width=\linewidth]{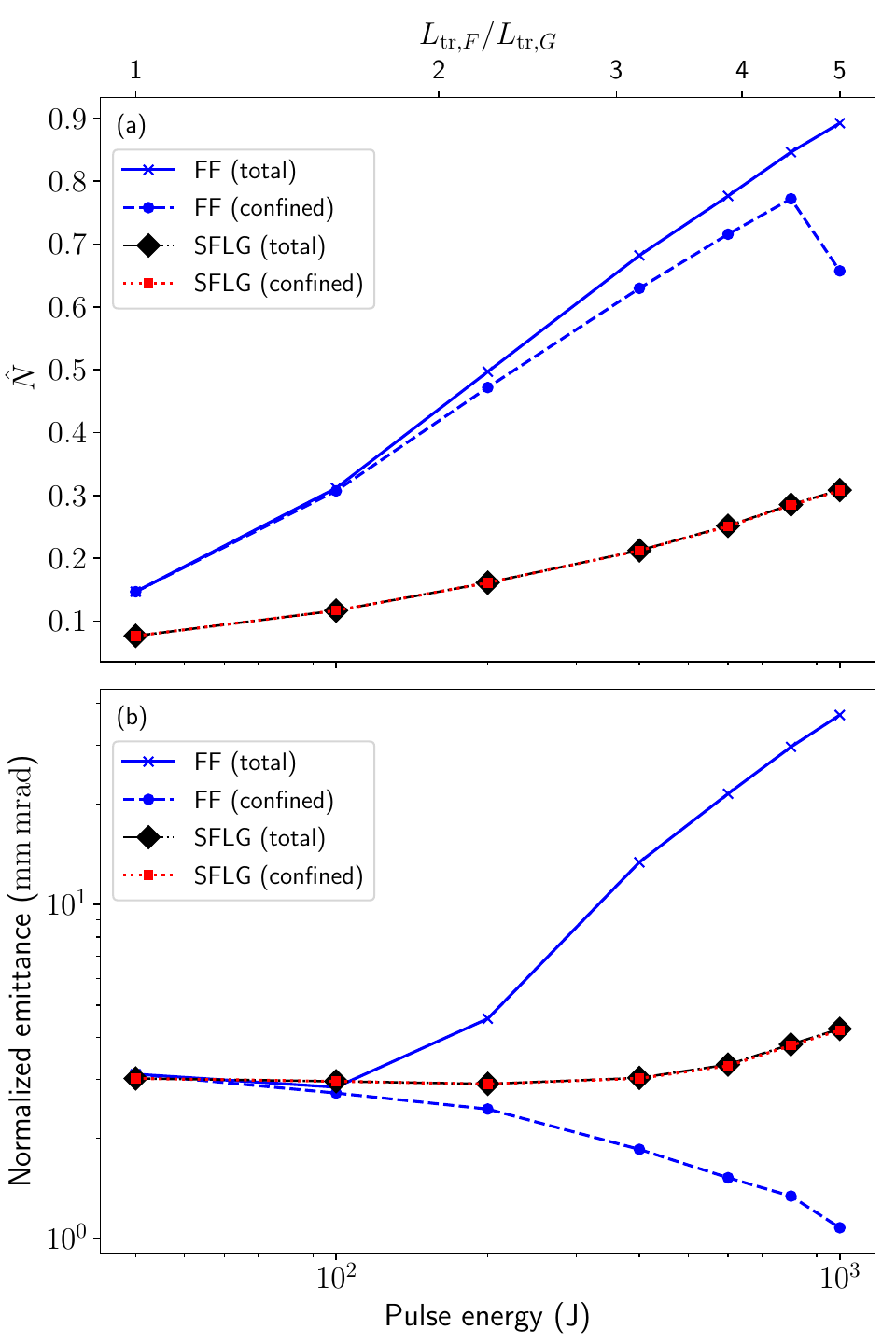}
	\end{center}
       \vspace{-0.8cm}
	\caption{Simulation results comparing equal-peak-intensity FF and SFLG pulses with a fixed FF-pulse waist and varying SFLG-pulse waist. The waist of the SFLG pulse is varied between $2.4$ and $5.4~\mu\mathrm{m}$ (resulting in SFLG energies between $40~\mathrm{J}$ and $1000~\mathrm{J}$ and corresponding ratios $L_{\mathrm{tr},F}/L_{\mathrm{tr},G}$ going from 1 to 5 according to Eq. \eqref{L_F_L_G}). (a) Total and confined charged-particle yields. (b) Normalized emittance along the polarization axis. All quantities are evaluated at the end of the interaction.} 
    %\label{Comparison}
    \label{EI}
\end{figure}

Unlike in Fig.~\ref{Comparison}, where the SFLG pulse serves as a fixed reference for each pulse energy, here the parameters of both pulses vary with energy. We therefore present the charged-particle yields for both pulses rather than their ratios. In Fig.~\ref{EI}(a), 
 we can see a significant enhancement of the total and confined charged-particle yields for the FF pulse due to the longer pulse lengths, which allow for a longer interaction time and provide a geometric advantage, as the photons near the center of the photon beam have enough time to spread and thus move closer to the ring of peak intensity. Furthermore, $L_{\mathrm{tr},L}$ is significantly greater for the FF pulses, as indicated by the upper horizontal axis of Fig.~\ref{EI} and in agreement with Eq. \eqref{L_F_L_G}. Although the angular spread of the charged particles varies relatively little between $600$ and $1000~\mathrm{J}$, the longer FF pulses allow the charged particles to propagate farther. For the ultrarelativistic particles considered here, $v_z\approx-\cos\theta\approx-(1-\theta^2/2)$, where the characteristic angle scales as $\theta\sim\xi_{\mathrm{peak},F}/\gamma$, as discussed in Sec.~\ref{sec:PoEW}. Nevertheless, the differences in longitudinal velocity accumulate during propagation, giving a longitudinal separation that scales as $\Delta z\sim\tau_F\Delta(\theta^2)/4$. Consequently, the longitudinal extent of the beam increases with pulse duration, becoming most pronounced for the 1 kJ FF pulse. The head of the beam can then undergo free propagation and spread transversely while the tail is still inside the pulse. This explains the small reduction in the number of confined charged particles observed for the 1 kJ FF pulse. In contrast, the increasing waist of the SFLG pulses allows confinement for most of the pairs produced, resulting in nearly overlapping curves.

Figure \ref{EI}(b) shows the normalized emittance for the FF and SFLG pulses along the polarization axis (see Eq. \eqref{emitt}). At fixed peak intensity, the mean energy of the confined charged particles decreases from approximately $800$ to $63~\mathrm{MeV}$ ($940$ to $220~\mathrm{MeV}$) for the FF (SFLG) pulses as the pulse energy increases from $40~\mathrm{J}$ to $1~\mathrm{kJ}$. The considerably more pronounced reduction for the FF pulses is consistent with enhanced radiative cooling due to their longer interaction lengths. In the SFLG case, however, the increasing initial photon bunch radius and radius of confinement lead to a larger transverse spatial spread of the confined charged particles, which contributes to the normalized emittance through the factor $\langle y^2\rangle$. This effect ultimately outweighs the reduction in emittance associated with radiative cooling. When all pairs are considered for the FF pulse, the physical explanation for the large normalized emittance is the same as that discussed in Sec.~\ref{sec:PoEW}. Again, for the physically important case of confined pairs, the FF pulse performs significantly better than the SFLG pulse.

\subsection{Intermediate Pulse Parameters}
\label{sec:Intermediate}

We now consider intermediate cases in which the SFLG pulse has a larger waist than the FF pulse but a higher peak intensity. We use the same initial photon bunch as in Sec.~\ref{sec:PoEW}, with spatial dimensions typical of LWFA electron beams.

The laser-pulse parameters considered in this subsection are as follows: pulse energy $U=1~\mathrm{kJ}$, FF-pulse waist $\sigma_{0,F}=2.4~\mu\mathrm{m}$, pulse duration $\tau_F=7500~\mathrm{fs}$, and nonlinearity parameters $\xi_{\mathrm{peak},F}=16$ and $\kappa_{\mathrm{peak},F}=0.94$. The SFLG-pulse waist varies in the range $2.4$–$5.4~\mu\mathrm{m}$, with the corresponding pulse durations ranging from approximately $300$ to $1500~\mathrm{fs}$ and nonlinearity parameters $\xi_{\mathrm{peak},G}=16$–$79$ and $\kappa_{\mathrm{peak},G}=0.94$–$4.7$. The two limiting configurations correspond to $L_{\mathrm{tr},F}/L_{\mathrm{tr},G}=5$ and $25$, while the intermediate configurations correspond to ratios of $10$, $15$, and $20$.

\begin{figure}
    \begin{center}
        \includegraphics[width=\linewidth]{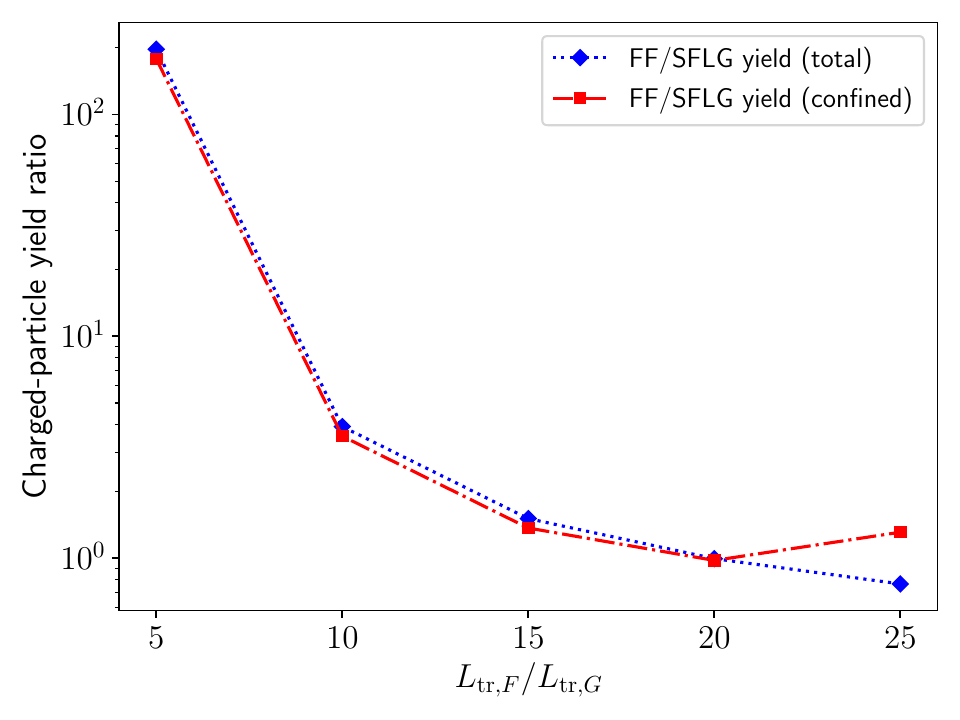}
    \end{center}
    \vspace{-0.8cm}
    \caption{Ratio of the total and confined charged-particle yields for an FF pulse with an energy of $1~\mathrm{kJ}$, a waist of $2.4~\mu\mathrm{m}$, and a duration of $7500~\mathrm{fs}$ to those for equal-energy SFLG pulses with varying waists and peak intensities. The points at $L_{\mathrm{tr},F}/L_{\mathrm{tr},G}=5$ and $25$ correspond to equal peak intensity and equal waist, respectively, while the remaining points correspond to intermediate configurations. All quantities are evaluated at the end of the interaction.}
    \label{Intermediate}
\end{figure}

As shown in Fig.~\ref{Intermediate}, when $L_{\mathrm{tr},F}/L_{\mathrm{tr},G}=20$ or $25$, the FF pulse provides a transport length more than an order of magnitude longer while producing comparable total and confined charged-particle yields. On the other hand, when $L_{\mathrm{tr},F}/L_{\mathrm{tr},G}=5$ or $10$, the FF pulse produces significantly more charged particles, with yields over two orders of magnitude larger for a ratio of $5$ and several times larger for a ratio of $10$. Thus, extending the transport length of the SFLG pulse toward that of the FF pulse leads to a substantial reduction in its pair-production yield.
Finally, we note that the SFLG pulse considered in Sec.~\ref{sec:PoEI} also has $L_{\mathrm{tr},F}/L_{\mathrm{tr},G}=5$, but produces substantially more pairs than the corresponding SFLG pulse considered here (see Fig.~\ref{EI}(a)). This highlights the importance of the transverse photon-bunch dimensions being comparable to the laser waist for efficient pair production. For the LWFA-like photon bunch considered here, significantly fewer pairs are produced because the dense central region of the photon bunch does not sufficiently overlap with the ring of peak intensity.

\section{Discussion of the results}
\label{sec:discussion}
The potential application of FF pulses with $\ell=1$ OAM to transport electron-positron pairs produced by a separate high-intensity laser has already been discussed \cite{Formanek:2023zia}. The peak intensity for the FF pulse used to generate a transport length of $1~\mathrm{mm}$ at $1~\mathrm{kJ}$ is of the order of $10^{20}~\mathrm{W/cm^2}$; an intensity one order of magnitude lower for $\ell=0$ has been demonstrated experimentally \cite{Liberman2026PRR, Liberman2026FFLWFA,Arrowsmith_2026}. Here, we have shown with simulations that a simpler setup can be used involving a single pulse to both produce pairs and transport them to a designated target located millimeters away while maintaining a small transverse radius.

The study of charge-neutral electron-positron beams produced in our proposed setup may provide a pathway toward laboratory investigations of ultrarelativistic pair jets associated with astrophysical sources \cite{Blandford1977,Begelman1984,Goldreich1969,Wardle1998}. High-density charge-neutral electron-positron beams have been experimentally produced \cite{Sarri:2015jyr}. Current instabilities in an ultrarelativistic charge-neutral electron-positron beam produced via a Bethe-Heitler scheme, where a lead converter was placed adjacent to a plasma cell, have been studied \cite{Sarri2017}. Due to the beam divergence of $\sim 50~\mathrm{mrad}$, the converter had to be positioned within a few millimeters of the plasma cell. In contrast, the all-optical setup presented here may enable its injection into a plasma cell after millimeter-scale transport. The density of the beam produced in our setup is proportional to the number of primary photons. Furthermore, it is controllable to some extent by varying the pulse length and the intensity. The confined beams produced in our FF simulations and in the aforementioned experiment have divergences on the order of tens of milliradians.

Based on our FF simulations, the transverse spatial distributions of the confined charged particles are found to be well approximated by Gaussians, while the longitudinal density distribution is evaluated numerically. To achieve a peak density of $n_{\mathrm{peak},e^\pm}\sim10^{16}~\mathrm{cm}^{-3}$ in the laboratory frame, comparable in order of magnitude to the density reported by Sarri et al. \cite{Sarri:2015jyr}, approximately $2\times10^5$ confined electron-positron pairs are required. Since approximately $0.7$ pairs per initial $5$-$\mathrm{GeV}$ photon remain confined after millimeter-scale transport in our FF simulations, this would require an initial photon population of $N_{\gamma,0}\sim3\times10^5$. Laser-wakefield accelerators have demonstrated multi-GeV electron bunches with substantial charge and small angular divergence \cite{Gonsalves:2019wnc,Picksley:2024cdd}, while it was estimated that submicron transverse bunch sizes have also been experimentally reached \cite{los2024observation}. Considering a representative $100$-$\mathrm{pC}$ multi-GeV electron bunch with similar spatial dimensions to our initial photon beam, inverse Compton scattering could provide a source of multi-GeV photons. Such an electron bunch contains approximately $6\times10^8$ electrons, implying a required yield of $\sim5\times10^{-4}$ photons per electron with properties similar to those of the photon bunch considered in our simulations, which appears feasible for an appropriately configured scattering source. Since the confined electron-positron beam is nearly charge neutral, collective Coulomb repulsion is expected to be negligible. These estimates suggest that FF pulses may offer a promising route to generating and transporting dense, charge-neutral electron-positron beams.

In our simulations, we chose $\lambda_0=0.8~\mu\mathrm{m}$ corresponding to Ti:Sa lasers, which are widely used in SFQED experiments. However, decreasing the wavelength while reducing $\xi_{\mathrm{peak},F}$ to maintain the same laser power, with all other parameters fixed, would preserve $\kappa_{0,F}$ while reducing the angular divergence $(\sim\xi_{\mathrm{peak},F}/\gamma)$. Thus, the angular divergence could be further reduced while maintaining approximately the same pair yield for the FF pulse, provided that $\xi_{\mathrm{peak},F}\gg1$ and the ponderomotive barrier remains sufficient to confine the produced pairs.

The ability of FF pulses to confine and transport charged particles may facilitate their injection into plasma-based accelerators. For instance, a scheme based on the perpendicular collision of an ultrarelativistic electron beam with a high-intensity laser pulse has been proposed to produce positrons for injection into a plasma channel and subsequent direct laser acceleration \cite{Martinez2023}. Only a percent-level fraction of the generated positrons is redirected toward the laser propagation direction, and the transverse extent of the positron-focusing region is on the order of $10~\mu\mathrm{m}$. The FF-based setup may enable a much larger fraction of the produced positrons, confined within a micron-scale transverse radius, to be delivered to such a focusing region. In another scheme, high-quality positron beams have been produced experimentally by directing a laser-wakefield-accelerated electron beam onto a lead converter \cite{Streeter2024}. To facilitate injection into a plasma wakefield accelerator, the authors propose placing the accelerator directly behind the converter or employing a magnetic beamline for energy selection and controlled focusing. While the charged-particle beam produced and confined by the FF pulse contains both electrons and positrons, it can be transported over millimeter scales while maintaining a micron-scale transverse radius and a normalized emittance on the order of $1~\mathrm{mm\,mrad}$.

\section{Conclusion}
\label{sec:conclusion}
In conclusion, we explored a scheme for producing electron-positron pairs from a given photon source via NBWPP and subsequently transporting them while maintaining a tight bunch radius using the $\ell=1$ OAM variant of the FF pulse. We showed that the transport length $L_{\mathrm{tr},F}$ for an equal-energy FF pulse is more than an order of magnitude greater than that of an SFLG pulse of equal waist and several times greater than that of an SFLG pulse of equal intensity. Furthermore, for intermediate pulse parameters and a photon bunch with spatial and momentum properties similar to those of LWFA electrons, we find that the FF pulse produces significantly more pairs despite having an equal or lower peak intensity, provided that its transport length is no more than about ten times that of the SFLG pulse. 

We demonstrated greater control over the number of pairs, confined charged particles, and the normalized emittance for FF pulses because their transport length is not restricted by the Rayleigh length. In the case of an FF pulse and an SFLG pulse of the same energy and waist, the angular distribution of the charged particles produced by the FF pulse has a smaller standard deviation than that of the SFLG pulse, allowing a larger fraction of confined particles. While studying the case of equal energy and peak intensity, we found that the number of pairs and confined charged particles produced by the FF pulse, as well as its transport length, are several times greater than those of the SFLG pulse. The longer interaction time of the FF pulse also provides a geometric advantage, allowing photons near the center of the photon beam to spread out and thus move closer to the ring of peak intensity, thereby increasing their pair-production probability. Our results indicate that such a setup based on an FF pulse may facilitate further experiments requiring charge-neutral electron-positron beams.

\acknowledgments

M.R.U.R. would like to thank Tom Blackburn for useful discussions
regarding Ptarmigan and Stepan Bulanov for suggesting that decreasing the laser wavelength could further improve the angular distribution.

A.D.P. is partially supported by the U.S. National Science Foundation Mid-scale Research Infrastructure Program under Award No. PHY-2329970.

The work of J.P.P. is supported by the Air Force Office of Scientific Research under Award Number FA95502618195.

This material is based upon work supported by the U.S. Department of Energy [National Nuclear Security Administration] University of Rochester ``National Inertial Confinement Fusion Program'' under Award Number DE-NA0004144.

This report was prepared as an account of work sponsored by an agency of the United States Government. Neither the United States Government nor any agency thereof, nor any of their employees, makes any warranty, express or implied, or assumes any legal liability or responsibility for the accuracy, completeness, or usefulness of any information, apparatus, product, or process disclosed, or represents that its use would not infringe privately owned rights. Reference herein to any specific commercial product, process, or service by trade name, trademark, manufacturer, or otherwise does not necessarily constitute or imply its endorsement, recommendation, or favoring by the United States Government or any agency thereof. The views and opinions of authors expressed herein do not necessarily state or reflect those of the United States Government or any agency thereof.

\appendix 
\setcounter{figure}{0}
\renewcommand{\thefigure}{B\arabic{figure}}
\section{Ptarmigan Implementation}
\label{Ptarmigan}
Our numerical code implements the electromagnetic fields of the laser pulse, which are obtained from the derivatives of the four-potential for both the FF and the SFLG pulses, i.e., $\mathbf{E}_L=-\nabla A_{0,L}-\boldsymbol{\partial}\mathbf{A}_L/\partial t$ and $\mathbf{B}_L=\nabla\times\mathbf{A}_L$.

Following Ref.~\cite{Formanek:2023zia}, the exact fields for the FF beam are given by $\mathbf{E}_F=\sqrt{2}\frac{\mathcal{A}_{0,F}}{\sigma_\eta}e^{-r^2/\sigma_\eta^2}\bm{\mathcal{E}}$ and $\mathbf{B}_F=\sqrt{2}\frac{\mathcal{A}_{0,F}}{\sigma_\eta}e^{-r^2/\sigma_\eta^2}\bm{\mathcal{B}}$, where
\begin{align}
        \mathcal{E}_x = & \frac{r}{\omega_0 \sigma_\eta^2}\bigg(\frac{2xy}{\sigma_\eta \sigma_{0,F}} \sin \Psi_{0,2}-\cos\Psi_{2,1}\bigg), \label{Ex} \\
        \mathcal{E}_y = & \frac{r\sigma_{0,F}}{\sigma_\eta}T_1(2) + \frac{1}{\omega_0\sigma_\eta}T_2,\\
        %\sqrt{2}\frac{A_0}{\sigma_\eta} e^{-r^2/\sigma_\eta^2}
        \mathcal{E}_z = & \frac{\sigma_{0,F}}{\sigma_\eta}\left(\sin \Psi_{1,0}+\frac{2ry}{\sigma_\eta \sigma_{0,F}}\cos\Psi_{0,1}\right),\\
        \mathcal{B}_x= & \frac{r\sigma_{0,F}}{\sigma_\eta}T_1(1) + \frac{1}{\omega_0\sigma_\eta}T_2,\\
        \mathcal{B}_y= & -\mathcal{E}_x,\\
        \mathcal{B}_z= & \frac{\sigma_{0,F}}{\sigma_\eta}\left(\cos\Psi_{1,0}-\frac{2rx}{\sigma_\eta \sigma_{0,F}}\cos\Psi_{0,1}\right), \label{Bz}
\end{align}
and
\begin{equation}
    \begin{split}
        T_1(j)=&\left((-1)^j\omega_0 -\frac{r^2}{\eta_0\sigma_\eta^2}\right)\sin\Psi_{0,0}\\
        &+\frac{\sigma_{0,F}}{\eta_0\sigma_\eta}\left(\sin\Psi_{0,0}-\frac{2 r^2 \eta}{\sigma_\eta^2 \eta_0}\cos\Psi_{0,1}\right),
        \end{split}
\end{equation}

\begin{equation}
    T_2=\frac{2ry^2}{\sigma_\eta^2\sigma_{0,F}}\sin\Psi_{0,1}-\frac{2y}{\sigma_\eta}\cos\Psi_{1,1}.
\end{equation}
The fields for the SFLG pulse are not given explicitly, as they can be obtained by taking the derivatives of Eqs.~\eqref{eq:potentialSFLGAy} and \eqref{eq:potentialSFLGA0} within the paraxial approximation.

To turn the laser beam into a pulse having finite duration and energy, we use the following smooth envelope:
\begin{equation}
    g(\phi)=\begin{cases}10\left(\frac{\phi_1}{L_r}\right)^3-15\left(\frac{\phi_1}{L_r}\right)^4+6\left(\frac{\phi_1}{L_r}\right)^5, & \text{ramp on}\\
    1, & \text{flattop},\\
    -10\left(\frac{\phi_2}{L_r}\right)^3-15\left(\frac{\phi_2}{L_r}\right)^4-6\left(\frac{\phi_2}{L_r}\right)^5, & \text{ramp off},\\
    0, &\text{else},
    \end{cases}
\end{equation}
where $\phi_1=\phi+(\tau_{L}+L_r)/2$, $\phi_2=\phi-(\tau_{L}+L_r)/2$, and the parameters $L_s$ and $L_r$ denote the lengths of the flattop region and each ramp, respectively. The total pulse length $\tau_{L}=L_\mathrm{s}+2(L_r/2)=L_s+L_r$ corresponds to the distance between the midpoints of the ramps. As a function of $\phi$ the ramp-on region is given by the inequalities
$-L_r-L_s/2<\phi<-L_s/2$,
followed by the flattop region given by
$|\phi|\leq L_s/2$,
and finally the ramp-off region given by
$L_s/2<\phi<L_s/2+L_r$
\cite{Formanek:2021bpw}.
The envelope smoothly increases from zero to unity over the ramp-on region, remains unity throughout the flattop region, and smoothly decreases to zero over the ramp-off region. Multiplying the fields of either an FF or an SFLG by a finite temporal envelope gives a good approximation of the physical fields, which solve Maxwell’s equations, provided that the envelope varies slowly on the scale of the laser wavelength \cite{ramsey2023exact,Formanek:2021bpw}.

%This provides a leading-order approximation to finite-energy laser fields when the pulse duration is much longer than the optical period \cite{ramsey2023exact}. 
%This gives us the leading-order correction for finite-energy fields \cite{ramsey2023exact}.

For each simulation, at least $10^4$ unpolarized initial photons are sampled from the prescribed photon distribution, with this number increasing with the transverse size of the photon bunch in Sec.~\ref{sec:PoEI} to maintain a constant volumetric sampling density. Since collective effects are not included in the simulations, the number of sampled photons determines the statistical accuracy of the reported quantities rather than the physical density of the photon bunch. The number of sampled photons is chosen to ensure statistical convergence. Photons emitted via NCS can also undergo NBWPP. The simulation time step is determined automatically by Ptarmigan to ensure numerical accuracy~\cite{Blackburn2023}.

The photon bunch is initially positioned such that its center coincides with the center of the laser pulse at $t=x=y=z=0$ for both configurations. In the FF case, the center of the photon bunch thus copropagates with the focal plane of the pulse. Additionally, the center of the photon beam freely propagates for $20~\mu\mathrm{m}$ along the propagation axis before entering the pulse. For all simulations, the ramps have a duration of $20~\mathrm{fs}$ to keep the flattop pulse shape experimentally realistic.

\section{Benchmark with a two-dimensional uniform photon bunch}

\label{broaduniform}

\subsection{FF pulses}

\label{benchmarkFF}
From Ref.~\cite{Baier_b_1998}, an interpolation formula for the pair-production rate in the LCFA regime is given by
\begin{equation} \label{interp}
    \frac{dP_\pm}{dt}= \frac{m^2}{\omega}C\kappa e^{-8/3\kappa} \left[(1+C_1\kappa)^{-1/3}+(1+C_2\kappa)^{-1/3}\right],
    %\left(\frac{3}{8}\right)^{3/2} \frac{A}{2}e^{-8/3\kappa}
\end{equation}
where $C=(3/8)^{3/2}\alpha/2$, $C_1=0.094$, and $C_2=0.94$. Since the above formula is accurate to within $3\%$ of the exact rate, it is used as a starting point in this appendix to derive the analytical estimates and obtain the numerical integrals with which we can benchmark the new modules implemented in Ptarmigan. To this end, we derive analytically the expected number of pairs for a uniform photon beam with a radius greater than the laser waist and no angular divergence. The photon beam lies in the focal plane of the FF pulse and copropagates with its peak intensity region. Note that this configuration is not practical for transport, as the larger area of the region $r>r_{0,F}$ results in most pairs being produced outside $r=r_{0,F}$, where the ponderomotive force pushes them away from the propagation axis. We also assume a flattop temporal envelope and that $\tau_F\gg\lambda_0$.

Since our FF pulses have $\kappa_F$ (see Eq.~(\ref{kappaF})) on the order of unity, to obtain an estimate for $\hat{N}_\pm$, we keep the expression
$\left[(1+C_1\kappa_F)^{-1/3}+(1+C_2\kappa_F)^{-1/3}\right]$, which starts to vary significantly when $\kappa_F\gg1$, at the peak value of $\kappa_F$ for a given $r$. Owing to the periodicity of the integrand, we can set $\theta=0$ in $\Psi_{0,0}$ when integrating over a complete period. The time integral is dominated by the region near the peak at $t=\pi/(4\omega_0)$. Hence, for the rest of the expression, we expand $\sin\Psi_{0,0}$ to second order in $t$ about this point to obtain
\begin{equation} \label{PatR}
\begin{split}
P_\pm(r) \approx&
\frac{\tau_F}{\lambda_0}
\frac{m^2}{\omega_0\omega}
\frac{\sqrt{3\pi}}{32}C \\
&\times\Bigg[
\left(1+C_1\kappa_{0,F}\frac{\sqrt{2}r}{\sigma_{0,F}}
e^{-r^2/\sigma_{0,F}^2}\right)^{-1/3}\\
&+\left(1+C_2\kappa_{0,F}\frac{\sqrt{2}r}{\sigma_{0,F}}
e^{-r^2/\sigma_{0,F}^2}\right)^{-1/3}
\Bigg]f(r),
\end{split}
\end{equation}
where
\begin{equation}
\begin{split}
    f(r)=&\left(\kappa_{0,F}\frac{\sqrt{2}r}{\sigma_{0,F}}\right)^{3/2}\left(16-3\kappa_{0,F}\frac{\sqrt{2}r}{\sigma_{0,F}} e^{-r^2/\sigma_{0,F}^2}\right)\\
    &\exp\left(-\frac{4\sqrt{2}\sigma_{0,F}}{3\kappa_{0,F} r e^{-r^2/\sigma_{0,F}^2}}-\frac{3r^2}{2\sigma_{0,F}^2}\right).
    \end{split}
\end{equation}
$P_\pm(r)$ can only be interpreted as a probability when $P_\pm(r)\ll1$. The time integral given by Eq.~\eqref{PatR} agrees with its numerical counterpart to within $7\%$ for the parameters of the FF pulses used in this paper.

If the radius $R_b$ of the photon bunch satisfies $R_b\gtrsim\sigma_{0,F}$, the number of pairs produced directly by primary photons (equivalently, the number of primary-photon decays) per initial photon can be estimated as
\begin{equation} \label{Nhat}
    \hat{N}_{\pm,\mathrm{est}}\approx 2\pi \frac{\rho}{N_\gamma}\int_0^{\infty} dr~r P_\pm(r),
\end{equation}
where $\rho=N_\gamma/(\pi R_b^2)$ is the photon surface density and $N_\gamma$ is the number of primary photons. To estimate the integral in Eq.~\eqref{Nhat} analytically, we note that $f(r)$ is sharply peaked at the location of peak intensity, $r=r_{0,F}$. The major contribution to the radial integral therefore comes from the region around $r_{0,F}$. In order to simplify the integrand, we first expand $f(r)$ to second order about $r=r_{0,F}$:
\begin{equation}
    f(r) \approx f(r_{0,F})\left(1-\frac{A_2(\kappa_{0,F})}{A_1(\kappa_{0,F})\sigma_{0,F}^2}(r-r_{0,F})^2\right),
\end{equation}
where $A_1(\kappa_{0,F})=3\kappa_{0,F}(16-3\kappa_{0,F}e^{-1/2})$ and $A_2(\kappa_{0,F})=256e^{1/2}+96\kappa_{0,F}-45\kappa_{0,F}^2e^{-1/2}$. We then approximate $f(r)$ by a Gaussian that reproduces its peak value and curvature at $r_{0,F}$, thereby retaining its local behavior through second order about $r_{0,F}$:
\begin{equation}
    f(r) \approx f(r_{0,F})\exp\left(-\frac{A_2(\kappa_{0,F})}{A_1(\kappa_{0,F})\sigma_{0,F}^2}(r-r_{0,F})^2\right).
\end{equation}
To estimate the radial integral analytically, we also utilize the fact that $P_\pm(r)$ is sharply peaked at $r_{0,F}$, which implies
\begin{equation}
\int_0^\infty dr~rP_\pm(r)\approx r_{0,F}\int_{-\infty}^\infty dr~P_\pm(r).
\end{equation}
The estimated radial integral agrees with its numerical counterpart to within $5\%$ for the parameters of the FF pulses used in this paper. We can then analytically obtain
\begin{equation} \label{NhatEst}
\begin{split}
        \hat{N}_{\pm,\mathrm{est}} \approx& \alpha\frac{3\pi e^{-3/4}}{1024} \frac{\tau_F}{\lambda_0} \frac{m^2}{\omega_0 \omega}\left(\frac{\sigma_{0,F}}{R_b}\right)^2\exp\left(-\frac{8}{3\kappa_{0,F}e^{-1/2}}\right)\\
        &\kappa_{0,F}^{1/2}A_1\left(\kappa_{0,F}\right)\Big[(1+C_1\kappa_{0,F} e^{-1/2})^{-1/3}\\
        &+(1+C_2\kappa_{0,F} e^{-1/2})^{-1/3}\Big]\sqrt{\frac{A_1(\kappa_{0,F})}{A_2(\kappa_{0,F})}}.
\end{split}
\end{equation}
This final estimate agrees with the numerical double integral over $t$ and $r$ to within $9\%$ for the parameters of the FF pulses used in this paper. Equation~\eqref{NhatEst} provides a reliable estimate for the number of pairs produced as long as $P_0\ll1$, where $P_0=P_\pm(r_{0,F})$. Otherwise, we can estimate the number of decays of the primary photons, $\hat{D}_{\pm,\text{est}}$, by replacing $P_\pm(r)$ with $1-e^{-P_\pm(r)}$ in the integral of Eq.~\eqref{Nhat}:
\begin{equation}
\begin{split}
     \label{Dhat}
        \hat{D}_{\pm,\mathrm{est}} \approx & 2\pi \frac{\rho}{N_\gamma}\int_0^{\infty} dr~r \left(1-e^{-P_\pm(r)}\right)\\
                    \approx& 2\pi \frac{\rho}{N_\gamma}\int_0^{\infty} dr~r P_\pm(r)\left(1-\frac{P_0}{2!}
                    +\frac{P_0^2}{3!}-\ldots\right)\\
                    \approx & \hat{N}_{\pm,\mathrm{est}} \left(1-\frac{P_0}{2!}+\frac{P_0^2}{3!}-\ldots\right)\\
                    =& \hat{N}_{\pm,\mathrm{est}} \frac{1-e^{-P_0}}{P_0},
\end{split}
\end{equation}
where, in going from the first to the second line, we factored out $P_\pm(r)$ from $1-e^{-P_\pm(r)}$ and exploited the fact that $P_\pm(r)$  is sharply peaked at $r_{0,F}$. Note that the remaining factor $(1-e^{-P_\pm(r)})/P_\pm(r)$ is finite at $P_\pm(r)=0$ and can therefore be treated as a smooth function of $r$.

\begin{figure}
	\begin{center}
		\includegraphics[width=\linewidth]{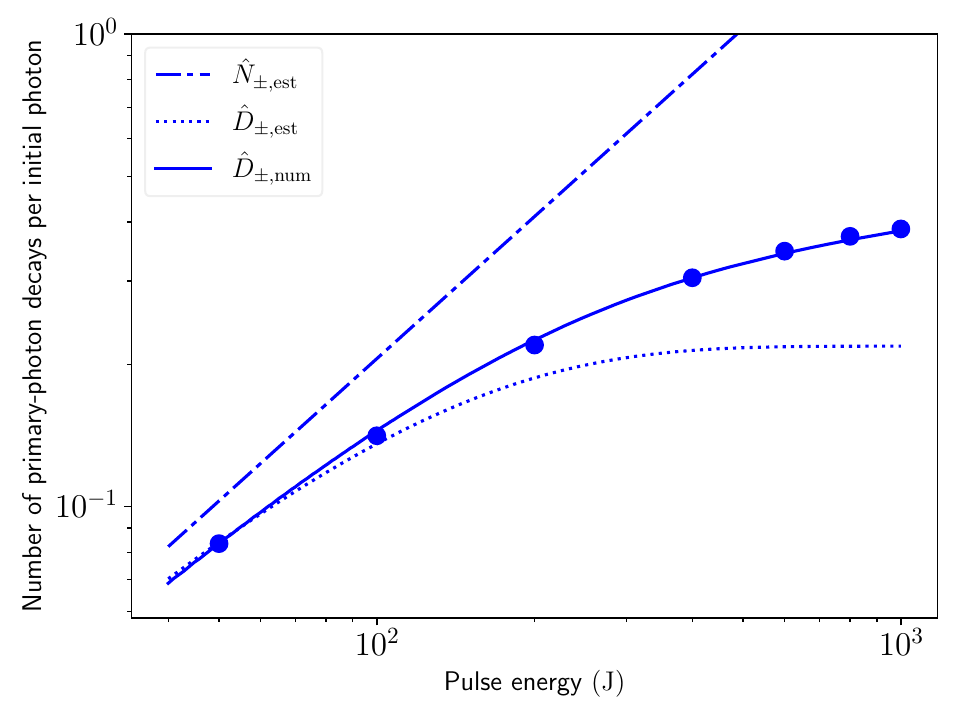}
	\end{center}
       \vspace{-0.8cm}
	\caption{Number of primary-photon decays per initial photon for FF pulses. The dash-dotted, dotted, and solid curves correspond to Eqs.~\eqref{NhatEst}, \eqref{Dhat}, and \eqref{eq:Dnum}, respectively. The dots show the simulation results.} 
    %\label{Comparison}
    \label{DecayF}
\end{figure}

For comparison with the analytical estimates, we also numerically evaluate the number of decays of primary photons per initial photon using
\begin{equation} \label{eq:Dnum}
    \hat{D}_{\pm,\mathrm{num}} =
    \frac{1}{\pi R_b^2}\iint_\mathcal{D} dx\,dy
    \left[1-\exp\left(-\int dt\,
    \frac{dP_\pm(r,t)}{dt}\right)\right],
\end{equation}
where $\mathcal{D}$ is the region in the $xy$ plane containing the photon bunch. The calculation assumes a flattop temporal envelope without ramps and does not rely on the approximations introduced above to perform the time and radial integrations analytically. The numerical results for the FF pulse are shown by the solid blue curve in Fig.~\ref{DecayF}
and agree with the simulations at the percent level. Note that the simulations, as before, include the effects of the ramps.

To generate Fig.~\ref{DecayF}, we use a $5~\mathrm{GeV}$ uniform photon beam with $R_b=2\sigma_{0,F}$ and the same beam configuration used to derive Eqs.~\eqref{Nhat} and \eqref{Dhat}, with no angular divergence, longitudinal extent, or energy fluctuations. The laser parameters are identical to those in Fig.~\ref{Motivation}. Approximately $70\%$ of the pairs are produced outside the ring of peak intensity, owing to the larger effective area for pair production in the region $r>r_{0,F}$ compared with the region $r<r_{0,F}$. The outward ponderomotive force acting on these particles prevents their confinement, making this configuration impractical for transport.

The analytical estimate given by Eq.~\eqref{NhatEst} provides the expected scaling at lower energies but overestimates the yield at higher energies when the condition $P_0\ll1$ is no longer satisfied. The estimate in Eq.~\eqref{Dhat} agrees more closely with the simulation results and exhibits the expected saturation at higher energies.

\subsection{SFLG pulses}
\label{benchmarkSFLG}
\begin{figure}
	\begin{center}
		\includegraphics[width=\linewidth]{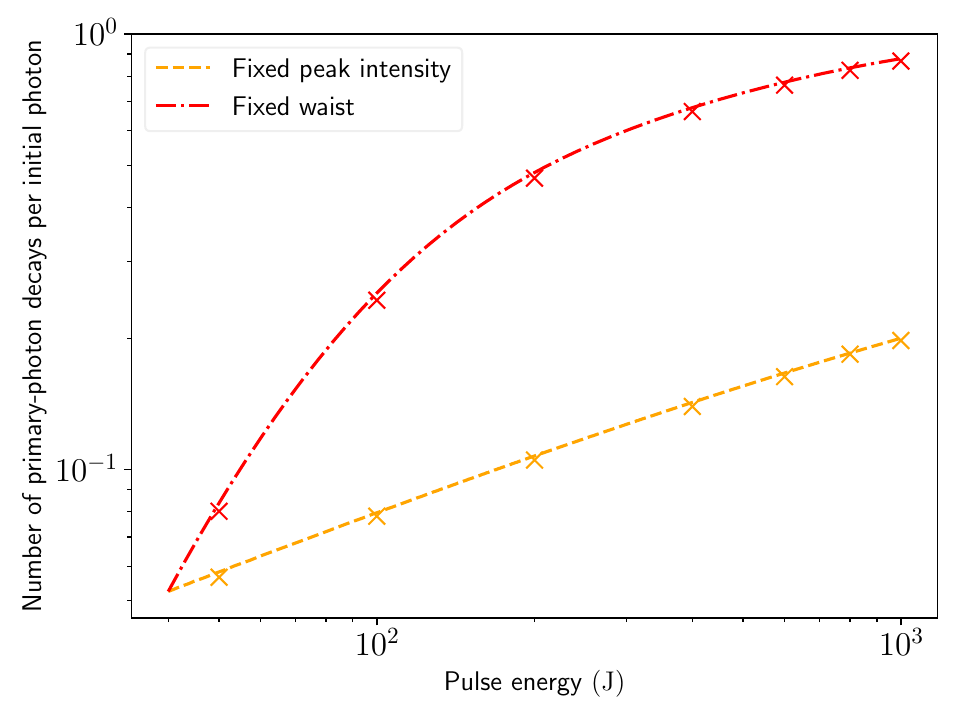}
	\end{center}
       \vspace{-0.8cm}
	\caption{Number of primary-photon decays per initial photon for SFLG pulses. The curves correspond to numerical evaluations of Eq.~\eqref{eq:Dnum}. The crosses show the simulation results.} 
    %\label{Comparison}
    \label{DecayG}
\end{figure}

For the SFLG pulses, we consider the same photon-bunch configuration as in the previous subsection, with $R_b=2\sigma_{0,G}$ and the laser parameters identical to those in Fig.~\ref{Motivation}. Due to the longitudinal variation of the spot size of the SFLG pulse, the analytical approach used in the previous subsection is not readily applicable. We therefore benchmark the simulation results against numerical evaluations of Eq.~\eqref{eq:Dnum}. As shown in Fig.~\ref{DecayG}, 
the numerical predictions agree with the simulation results at the percent level for both SFLG configurations.

A comparison of Figs.~\ref{DecayF} and \ref{DecayG} shows that, under the assumptions considered in this appendix, the number of primary-photon decays per initial photon is larger for the SFLG pulse than for the FF pulse at equal waist, whereas the opposite is observed at equal peak intensity. Note, however, that the yields obtained in this appendix differ from those presented in the main text because of the different spatial and angular distributions of the initial photon bunches.

In particular, the finite angular divergence of the photon bunches considered in the main text allows photons initially located near the axis to move toward the ring of peak intensity during their extended interaction with the FF pulse. For example, a photon propagating at an angle of $1~\mathrm{mrad}$ with respect to the axis undergoes a transverse displacement of $1~\mu\mathrm{m}$ over a propagation distance of $1~\mathrm{mm}$, which is comparable to the radius of the ring of peak intensity of the FF pulse. The extent to which this effect enhances pair production depends, however, on the initial transverse size of the photon bunch. While photons initially located inside the ring of peak intensity encounter stronger fields as they move radially outward toward the ring, photons initially located outside the ring may move toward regions of even lower intensity. Consequently, in the presence of angular divergence, the relative advantage of the FF pulse in producing pairs is expected to be greater for photon bunches initially concentrated within the ring of peak intensity than for those extending well beyond it.

The broad uniform photon bunch with no angular divergence considered here is chosen for benchmarking purposes. For practical applications, however, it is desirable to produce pairs predominantly within the ponderomotive barrier to facilitate their confinement and transport. In this respect, the Gaussian photon bunches considered in Secs.~\ref{sec:PoEW} and \ref{sec:Intermediate}, with finite angular divergence and characteristic transverse dimensions smaller than $r_{0,L}$, are more representative of realistic experimental conditions.

\bibliography{references}

\end{document}